\documentclass[aps,pra,reprint,superscriptaddress]{revtex4-2}

\usepackage[T1]{fontenc}
\usepackage[utf8]{inputenc}
\usepackage{amsmath,amssymb,bm,mathtools}
\usepackage{graphicx}
\usepackage{xcolor}
\usepackage{booktabs}
\usepackage{placeins}
\usepackage[colorlinks=true,allcolors=blue]{hyperref}
\usepackage{orcidlink}

\newcommand{\ket}[1]{\left|#1\right\rangle}
\newcommand{\bra}[1]{\left\langle#1\right|}

\newcommand{\Diss}{\mathcal{D}}

\begin{document}

\title{Preparation Geometry and Thermal Constraints on Collective Quantum Relaxation}

\author{Sinara S. Dourado\,\orcidlink{0009-0006-5537-4925}}
\affiliation{{Departamento de F\'isica, Universidade Federal de S\~ao Carlos, 13565-905 S\~ao Carlos, S\~ao Paulo, Brazil}}
\author{Ciro Micheletti Diniz\,\orcidlink{0000-0002-7602-0468}}
\affiliation{{Departamento de F\'isica, Universidade Federal de S\~ao Carlos, 13565-905 S\~ao Carlos, S\~ao Paulo, Brazil}}
\author{G. D. de Moraes Neto~\orcidlink{0000-0003-4273-8380}}
\email{gentil.neto@hibiuh.edu.cn}
\affiliation{Department of Fundamental Sciences, Hainan Bielefeld University of Applied Sciences, Danzhou, Hainan 578101, China}

\begin{abstract}
Initial-state preparation can accelerate equilibration without changing the environment or stationary state. We investigate how thermal connectivity, transition rates and quantum coherence govern this control in an interacting collective spin. At zero temperature, a preparation can avoid a slow transition by starting below it; with thermal absorption, suppressing slow relaxation instead requires spectral cancellation. For finite reversible birth--death ladders with positive energy gaps and finite positive limiting downward rates, we obtain the exact maximum excited-state population compatible with slow-mode cancellation at sufficiently low temperature. It equals the first absorption rate divided by the population relaxation gap and is attained uniquely by a mixture of the two lowest levels. The admissible preparations contract exponentially towards the ground state, even when an extended family avoids the slowest decay at exactly zero temperature. This singular change in preparation geometry occurs despite continuous finite-time dynamics. A single collective spin rotation selects a unique spin-coherent cancellation probability, whereas no nonstationary Gibbs preparation achieves this cancellation. Dephasing and nonlinear phase transformations distinguish population control from coherence and phase control: the entire trace-distance curve is invariant under diagonal phase changes for resolved transitions, but collective decay channels can break this symmetry. We quantify equilibration-time gains at prescribed accuracies and estimate the precision required to observe accelerated relaxation. An analytical gap bound shows why a locally accurate oscillator approximation can miss the global relaxation process. These results connect general stochastic relaxation constraints to accessible quantum preparations and establish distinct conditions for spectral acceleration, Mpemba inversions and operational gains.
\end{abstract}

\maketitle

\section{Introduction}
\label{sec:introduction}

The initial distance from equilibrium does not necessarily determine how rapidly a system relaxes. In the original thermal Mpemba problem, a hotter preparation can cool more rapidly than a colder one under the same conditions; more generally, a state initially farther from equilibrium can overtake one that starts closer~\cite{MpembaOsborne1969,LuRaz2017,Klich2019}. Classical studies of anomalous cooling and heating have revealed the importance of competing relaxation processes in determining the evolution of nonequilibrium states~\cite{Lasanta2017,Kumar2020,Kumar2022,GalRaz2020,BaityJesi2019,BechhoeferReview2021,Teza2026}. The reversal of relaxation order also depends on how departure from equilibrium is quantified: states that exchange their energy ordering need not exhibit the same inversion in a distance between probability distributions~\cite{BiswasDistance2023}. Thermomajorization provides a stronger ordering criterion that does not depend on the choice of a particular thermodynamically contractive distance~\cite{VuHayakawa2025}. In quantum systems, even preparations with identical energy and populations can differ in their coherences and, consequently, in their relaxation dynamics.

The spectral description of relaxation connects these differences to the amplitudes of the decay modes. A long-lived mode can contribute very little if its overlap with the initial state is small. Exact cancellation of the slowest contribution can produce a strong Mpemba inversion when a preparation initially farther from equilibrium is compared with one that retains this mode~\cite{LuRaz2017,Klich2019}. In open quantum systems, population and coherence modes can have different lifetimes, and unitary preparation, collective spin rotations and other state-control protocols can suppress slow components without altering the subsequent dynamics~\cite{Carollo2021,Kochsiek2022,Moroder2024,Summer2026ResourceMpemba,HongSteering2026}. Experiments have demonstrated inverse and strong Mpemba relaxation, including acceleration through removal of a slow coherence~\cite{Shapira2024,ZhangStrong2025,Zhan2026Coherence}. In isolated many-body systems, related inversions arise during the relaxation of symmetry-breaking observables rather than through thermalization by an external reservoir~\cite{Joshi2024,Rylands2024,YamashikaAres2026,AresReview2025}. For a fixed thermal generator, the spectral criterion leaves open the physical question of which preparations are capable of eliminating its slow processes. A useful preparation protocol must also account for the decay modes of the complete quantum state, the time required to reach a prescribed accuracy and the precision with which the initial state can be prepared.

Collective emission provides a particularly instructive setting for these questions because the transition strengths vary across the Dicke ladder in the absence of interactions~\cite{Dicke1954,Lehmberg1970I,Lehmberg1970II,Agarwal1970,GrossHaroche1982}. Exact solutions of the superradiant cascade describe the dependence on initial excitation and the consequences of repeated decay rates~\cite{Lee1977,Lee1977II,HolzingerDicke2026}. Suitable population distributions in the noninteracting symmetric ladder can exhibit energy and trace-distance inversions~\cite{SantosDicke2026} without requiring the absence of the slowest population mode. A distinct collective mechanism involves protected spin sectors and their coupling through local dissipation~\cite{Saliba2026}, while degenerate bosonic modes coupled to a common thermal reservoir exhibit anomalous relaxation associated with their collective modes~\cite{deAraujo2026}. Recent studies of driven-dissipative Dicke models address acceleration through time-dependent preparation ramps and the restoration of parity symmetry~\cite{ProdiusKonarZakrzewski2026,ChenDickeSymmetry2026}. Within a single interacting ladder, the combination of spectral selectivity and thermal absorption raises a different question: how does the accessibility of a kinetic bottleneck determine the set of initial states capable of suppressing its slow relaxation contribution?

\begin{figure}[t]
  \centering
  \includegraphics[width=\columnwidth]{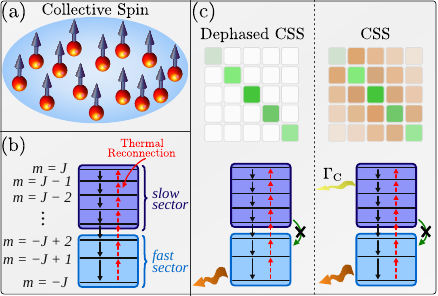}
  \caption{Schematic representation of preparation-controlled relaxation in an interacting collective spin system. (a) Ensemble of $N$ interacting two-level constituents confined to the symmetric Dicke sector $J=N/2$. (b) Illustrative anharmonic Dicke ladder, for $\chi<0$, exhibiting a hierarchy of slow and fast relaxation processes. At zero temperature, preparations supported below a slow transition (black solid arrows) can avoid the slowest decay process entirely, whereas thermal absorption at positive temperature (red dashed arrows) reconnects the ladder. (c) Comparison between a coherent spin state (CSS) and its dephased counterpart, characterized by identical Dicke populations (green diagonal elements) but different coherences (orange off-diagonal elements). Both preparations can cancel the slowest population mode (indicated by crosses), leaving a faster population relaxation rate (the thicker orange wavy arrows). However, the surviving coherences in the CSS introduce a slower independent decay rate $\Gamma_\mathrm{c}$ (the thinner yellow wavy arrow).} 
  \label{fig:conceptual-roadmap}
\end{figure}

We study a system of $N$ spins confined to its symmetric sector (Fig.~\ref{fig:conceptual-roadmap}(a)) whose collective Hamiltonian is given by
\begin{equation}
    H=\omega J_z+\frac{\chi}{N}J_z^2,
    \label{eq:hamiltonian}
\end{equation}
where $J_z$ is the collective spin projection of $N$ two-level constituents, $\omega$ is the noninteracting level spacing, and $\chi$ controls the anharmonicity. The interaction shifts the adjacent transition frequencies without altering the collective spin-flip matrix elements. A frequency-dependent thermal reservoir can therefore select a slow transition above the bottom of the ladder, a hierarchy that the collective matrix elements alone cannot produce for a flat response. The same separation of frequencies has been used to control thermal currents in collective engines and pumping and loss in collective batteries~\cite{DamasOtto2026,XuBattery2026}. Collective nonlinear interactions and emission have theoretical and experimental precedents in atomic, trapped-ion and superconducting systems~\cite{Leroux2010,Bohnet2016,Song2019,Glicenstein2022,Higgins2014}. Within a global weak-coupling description, distinct resolved transitions decay independently, whereas exactly degenerate transitions coupled through the same bath operator enter a collective jump~\cite{Davies1974,Davies1976,Lindblad1976,BreuerPetruccione}. These structures can generate identical population kinetics while producing different coherence dynamics.

The central result concerns the change in preparation freedom introduced by thermal absorption. A directed cascade permits a preparation below a slow transition to avoid it entirely. At positive temperature, the upward transitions make every level accessible, and suppression of the slowest population contribution requires balancing the signed contributions of the occupied levels. Although spectral cancellation is an established mechanism~\cite{Klich2019,Avitan2026,GelbwaserKlimovsky2026}, the cancellation criterion alone does not determine how far from the ground state the admissible preparations can lie. We derive the exact maximum excited-state weight and its unique optimizing distribution at sufficiently low temperature for finite reversible birth--death ladders with positive energy gaps and finite positive limiting downward rates. When the lowest slow edge lies above the first transition, the extended set of support-avoiding preparations at exactly zero temperature contrasts with the exponentially contracting set of thermal canceling preparations. This singularity is a property of preparation geometry rather than a discontinuity in finite-time dynamics. The result depends on the stochastic structure and rate assumptions, not on the Dicke matrix elements.

The choice of quantum states translates these population constraints into physically distinct controls. Changing the initial Gibbs temperature cannot cancel the first population mode away from equilibrium, whereas a collective rotation of the ground state selects a unique excitation probability within the coherent spin state (CSS) family. Statistical mixtures control the occupied levels and their weights, dephasing removes coherences at fixed populations and mean energy, and one-axis twisting changes relative phases while preserving the magnitudes of the initial Dicke-basis coherences. These comparisons separate population-mode cancellation from full-state acceleration. For independently resolved transitions, the latter is governed by the slowest supported population or coherence mode, and an exact diagonal-phase covariance guarantees identical trace-distance curves for phase-related preparations. Collective dissipative cross terms can break this symmetry, making the relative phases relevant even when population relaxation is unchanged.

The usefulness of preparation control depends on more than the decay exponent. Equal-energy states can excite different amplitudes of the slow population mode, and the ordering of CSS energies need not coincide with the ordering of their distances from equilibrium. The lifetimes and amplitudes of the surviving modes together determine the equilibration time at a specified target distance~\cite{BeatoTeza2026,MackinnonPaternostro2026}. Our finite-size comparisons and preparation-tolerance analysis connect the choice of collective rotation to the time advantage and the precision required to observe accelerated decay. The low-excitation oscillator correspondence also raises a question about the reliability of a preparation prescription derived from an effective model. Matching the mean occupation to its thermal value removes the first population contribution of the thermal oscillator~\cite{LonghiQHO2025,LonghiBosonic2024,Kheirandish2025}, but a slow upper-boundary transition of the collective ladder can constrain the global population gap. An analytical bound establishes why convergence of the local rates does not guarantee convergence of the global relaxation spectrum.

The different mechanisms lead to different experimental signatures. Population measurements can show whether a preparation avoids a slow transition and whether the slowest population contribution has been canceled. Energy measurements reveal crossings, while phase-sensitive observables or state reconstruction are needed when coherence controls the late-time decay. Sections~\ref{sec:physical-background}--\ref{sec:full-state} introduce the interacting Dicke ladder and its population and full-state relaxation. Sections~\ref{sec:general-formalism}--\ref{sec:thermal-reconnection} develop finite-temperature cancellation and the low-temperature preparation geometry. Sections~\ref{sec:large-n}--\ref{sec:implications} connect the finite ladder to its bosonic limit and translate the theory into preparation and readout protocols.

\section{Physical background and operational definitions}
\label{sec:physical-background}

\subsection{Relaxation criteria and operational measures}
\label{subsec:relaxation-criteria}

Let two initial states $A$ and $B$ evolve under the same generator towards the same stationary state. For a specified distance $D$ from equilibrium, a finite-time Mpemba inversion requires $D_A(0)>D_B(0)$ and $D_A(t)<D_B(t)$ at some later time. The initial energy does not in general determine the amplitudes of the relaxation modes, and a given observable need not detect all of them~\cite{SantosRLC2026}.

For the reversible population dynamics considered at positive temperature, the deviation from equilibrium has the expansion
\begin{equation}
  \begin{gathered}
    \delta p(t) = p(t)-\pi
    = \sum_{n=1}^{N} a_n r_n e^{-\lambda_n t},\\
    0<\lambda_1<\cdots<\lambda_N,
  \end{gathered}
  \label{eq:modal_decomposition}
\end{equation}
Here $p$ is the population distribution, $\pi$ its thermal stationary distribution, $r_n$ the right population modes, and $a_n$ their preparation-dependent amplitudes. A generic preparation has $a_1\neq0$ and approaches equilibrium with rate $\lambda_1$. If $a_1=0$, the slowest population mode is absent; a nonstationary population then relaxes with a faster asymptotic rate. In total-variation distance, this separation of asymptotic rates guarantees a strong Mpemba inversion against a reference that starts closer to equilibrium and retains the first mode~\cite{Klich2019,Teza2026}.

For a diagonalizable quantum Liouvillian with a unique stationary state and relaxing nonstationary modes, the eigenvalues may be complex and several modes may share the same decay rate. Acceleration beyond its slowest nonstationary decay rate requires the absence of every mode with that rate, not merely the cancellation of a population amplitude~\cite{Carollo2021,Kochsiek2022,Moroder2024,CaldasPires2026,AresReview2025}. A finite-time crossing can occur even when neither preparation removes the slowest mode. At zero temperature the population generator can also become defective, so polynomial factors may accompany the exponential decays.

We use units $\hbar=k_{\rm B}=1$ and write $\beta=1/T$. Let $\ket{k}$, with energies $E_k$, denote the $N+1$ states of the symmetric Dicke sector. Thermalization within this sector selects the Gibbs state
\begin{equation*}
	\begin{aligned}
		\rho_\beta
		&=\frac{e^{-\beta H}}{Z}
		=\sum_{k=0}^{N}\pi_k\ket{k}\!\bra{k},\\
		\pi_k&=\frac{e^{-\beta E_k}}{Z},
		\qquad
		Z=\sum_{j=0}^{N}e^{-\beta E_j}.
	\end{aligned}
\end{equation*}
The mean-energy excess
\begin{equation}
	\Delta E(\rho)
	=
	\operatorname{Tr}(H\rho)
	-
	\operatorname{Tr}(H\rho_\beta)
    \label{eq:mean energy excess}
\end{equation}
is a signed observable. On the same side of the thermal energy, the magnitude of this excess orders departures from equilibrium in energy. A crossing of signed excesses alone does not establish an inversion of $|\Delta E|$ if the preparations lie on different sides of equilibrium.

To compare the complete quantum states we use the trace distance
\begin{equation*}
	D_{\rm tr}(\rho,\rho_\beta)
	=
	\frac{1}{2}\left\|\rho-\rho_\beta\right\|_1,
\end{equation*}
where $\|X\|_1\equiv\operatorname{Tr}\sqrt{X^\dagger X}$ is the trace norm. The trace distance has the operational meaning of state distinguishability~\cite{Helstrom1976,FuchsVanDeGraaf1999}. For density matrices diagonal in the Dicke basis, write $p_k\equiv\langle k|\rho|k\rangle$ for the population of level $k$. Then
\begin{equation}
	D_{\rm tr}(\rho,\rho_\beta)
	=
	\frac{1}{2}
	\sum_{k=0}^{N}
	\left|p_k-\pi_k\right|,
    \label{eq:trace-distance-diagonal}
\end{equation}
so the full-state distance reduces to the total-variation distance $D_{\rm TV}(p,\pi)\equiv \tfrac12\sum_k|p_k-\pi_k|$ between the two population distributions.

At positive temperature, define $F_\beta(\rho)\equiv\operatorname{Tr}(H\rho)-\beta^{-1}S(\rho)$, with von Neumann entropy $S(\rho)=-\operatorname{Tr}(\rho\ln\rho)$, and the quantum relative entropy $D(\rho\Vert\sigma)\equiv\operatorname{Tr}[\rho(\ln\rho-\ln\sigma)]$.  The nonequilibrium free-energy excess,
\begin{equation*}
	\Delta F_\beta(\rho)
	=
	F_\beta(\rho)-F_\beta(\rho_\beta)
	=
	\beta^{-1}D(\rho\Vert\rho_\beta),
\end{equation*}
measures thermodynamic athermality relative to the full-rank sector Gibbs state~\cite{Summer2026ResourceMpemba}. Neither $\Delta F_\beta$ nor $\Delta E$ alone determines the slow-mode amplitude $a_1$.

\subsection{The interacting collective-spin ladder}
\label{subsec:collective-ladder}

We consider $N$ identical two-level constituents with collective spin projection $J_z$ and ladder operators $J_\pm$. Both the Hamiltonian and the collective system--bath coupling preserve $J^2$, so preparation in the fully symmetric sector $j=N/2$ confines the dynamics to that sector. The partition function above is restricted to this sector. We write $\ket{k}\equiv\ket{D_N^{(k)}}$ for the symmetric Dicke state with $k$ excitations, $k=0,\ldots,N$. These states satisfy
\begin{align*}
	J_z\ket{k}
	&=\left(k-\frac{N}{2}\right)\ket{k},\\
	J_-\ket{k}
	&=\sqrt{k(N-k+1)}\,\ket{k-1}.
\end{align*}
We denote the corresponding Dicke factor by $C_k\equiv k(N-k+1)$. It is the familiar collective enhancement of a Dicke transition~\cite{Dicke1954,Agarwal1970,Lee1977,Lee1977II,GrossHaroche1982} and is already present in the noninteracting collective spin.

The longitudinal interaction in Eq.~\eqref{eq:hamiltonian} makes the Dicke ladder anharmonic. Its eigenenergies are
	\[
		E_k = \omega\left(k-\frac{N}{2}\right)
		+\frac{\chi}{N}\left(k-\frac{N}{2}\right)^2,
	\]
and the adjacent Bohr frequencies are
\begin{equation}
    \Omega_k \equiv E_k-E_{k-1}
		=\omega+\frac{\chi}{N}(2k-N-1).
        \label{eq:Bohr frequencies}
\end{equation}
We take $\omega>0$ and restrict the parameters to $\Omega_k>0$ for every $k=1,\ldots,N$, so increasing the excitation number increases the energy. For $N>1$ this requires $|\chi|<N\omega/(N-1)$.

We use $G(+\Omega)$ for the total downward bath correlation spectrum, including any thermal occupation factor, rather than for a bare spectral density. For linear coupling to a bosonic thermal bath it is proportional to the spectral density multiplied by $1+n_B(\Omega)$, where $n_B(\Omega)=(e^{\beta\Omega}-1)^{-1}$. In the temperature comparisons below, we hold the downward response fixed and determine the upward rates by detailed balance. Such a family of thermal generators need not correspond to varying the temperature of a fixed microscopic spectral density.

The collective matrix element determines the intrinsic
strength of each Dicke transition, whereas the interaction
shifts the frequency at which it samples the reservoir.
Their interplay can produce regions of the ladder
characterized by markedly different downward rates,
as illustrated in Fig.~\ref{fig:conceptual-roadmap}(b). For $\chi<0$ and an increasing
reservoir response, the upper transitions sample lower
frequencies and can become slower than those near the
ground state. For a thermal bath with positive-frequency response $G(+\Omega)$, the resolved population rates are
\begin{equation*}
	d_k
	=
	C_k\,G(+\Omega_k),
	\qquad
	u_{k-1}
	=
	d_k e^{-\beta\Omega_k}.
\end{equation*}
The reverse rate follows from thermal detailed balance~\cite{BreuerPetruccione}. We assume $G(+\Omega_k)>0$ for all active edges and finite positive limiting downward rates as $T\to0$. At positive temperature every neighboring pair therefore communicates in both directions. The populations $p_k=\langle k|\rho|k\rangle$ obey
\begin{equation}
	\begin{aligned}
		\dot p_k
		& =d_{k+1}p_{k+1}+u_{k-1}p_{k-1}
		-(d_k+u_k)p_k,\\
		&\hspace{2.8cm} k=0,\ldots,N,
	\end{aligned}
	\label{eq:population-dynamics}
\end{equation}
where terms outside the Dicke ladder are absent. Detailed balance makes the Gibbs populations $\pi_k$ stationary. At zero temperature the upward rates vanish and the ground state is absorbing; the population generator becomes triangular with nonstationary eigenvalues $-d_1,\ldots,-d_N$.

A flat downward response leaves the downward-rate hierarchy determined by $C_k$, even for nonzero $\chi$. At positive temperature the interaction also changes the Gibbs weights and upward rates. Frequency-selective collective transitions have been explored in related spin systems~\cite{Higgins2014,Glicenstein2022}. In interacting collective heat engines and batteries, the separation of Dicke frequencies allows reservoir spectra to redistribute thermal currents and control charging~\cite{DamasOtto2026,XuBattery2026}. With the generator fixed, the resulting hierarchy of rates can instead be exploited through the choice of initial populations.

\subsection{Reservoir resolution and dissipative structure}
\label{subsec:reservoir-resolution}

The system couples to a thermal bath operator through the collective spin flip $J_++J_-$; its Bohr-frequency components determine the secular jump operators. The secular weak-coupling description requires bath correlations to decay on a timescale short compared with the relevant dissipative evolution. Distinct Bohr frequencies can be resolved when their separation also exceeds the relevant dissipative linewidths~\cite{Davies1974,Davies1976,BreuerPetruccione}. For $\chi\neq0$ and $N>1$, the neighboring transition separation is $2|\chi|/N$. In the resolved regime each edge has a separate lowering jump proportional to $\ket{k-1}\!\bra{k}$. At exact degeneracy, $\chi=0$, the transitions at frequency $\omega$ enter a common Fourier component of the single collective coupling,
\begin{equation*}
  \sum_{k=1}^{N}\sqrt{C_k}\,\ket{k-1}\!\bra{k}=J_- .
\end{equation*}
The population equation is the same as for separate edges with the same rates, but the common jump couples coherences. This distinction follows from the secular grouping of equal Bohr frequencies, not from the population rates alone.

When nonzero frequency separations become comparable to the dissipative scales, cross-frequency terms may survive the coarse-graining~\cite{FarinaGiovannetti2019,Trushechkin2021,Potts2021,VaarantaCattaneo2026}. The following analysis treats the resolved and exactly degenerate limits; a small nonzero splitting does not by itself justify replacing the resolved jumps by $J_-$.

\subsection{Preparation families and what they isolate}
\label{subsec:preparation-families}

A Dicke state $\rho_k=\ket{k}\!\bra{k}$ has a definite excitation number and no Dicke-basis coherence. At zero temperature its occupation fixes the downward path to the ground state. Mixtures of two Dicke levels,
\begin{equation*}
	\rho_{ij}(w)
	=
	w\ket{i}\!\bra{i}
	+(1-w)\ket{j}\!\bra{j},
	\qquad 0\le w\le1,
\end{equation*}
allow the mean energy and modal amplitudes to be varied continuously through the weight $w$.

A CSS is a product of identical single-spin superpositions,
\begin{equation*}
\ket{\theta,\varphi}=
\left(\sqrt{1-q}\ket{g}+\sqrt{q}e^{i\varphi}\ket{e}\right)^{\otimes N},
\end{equation*}
where $q=\sin^2(\theta/2)$ is the single-spin excitation probability, $\theta$ is the polar angle measured from the south pole, and $\varphi$ parametrizes the relative phase. Expanding this product state in the symmetric Dicke basis yields
\begin{align*}
	\ket{\theta,\varphi}
	&=\sum_{k=0}^{N}
	\sqrt{\binom Nk}
	(1-q)^{(N-k)/2}q^{k/2}e^{ik\varphi}\ket{k}.
\end{align*}
We write $\rho_{\rm CSS}=\ket{\theta,\varphi}\!\bra{\theta,\varphi}$. Varying $q$ shifts the binomial population distribution along the ladder, whereas varying $\varphi$ changes only the relative Dicke phases~\cite{Radcliffe1971,Arecchi1972}.

Two related preparations separate changes in population from changes in phase information. Complete dephasing of a CSS in the Dicke basis gives the dephased state
\begin{equation*}
	\rho_{\rm deph}(q)
	=
	\sum_{k=0}^{N}
	\binom Nk(1-q)^{N-k}q^k
	\ket{k}\!\bra{k}.
\end{equation*}

The distinction between these two preparations is illustrated in Fig.~\ref{fig:conceptual-roadmap}(c). Their density matrices have identical diagonal elements in the Dicke basis, represented in green, whereas the parent CSS also carries off-diagonal coherences, represented in orange. Since dephasing preserves the populations, the two preparations have the same mean energy and identical population-mode amplitudes. Their subsequent population relaxation is therefore indistinguishable under the dynamics considered here, while their full-state relaxation can differ. This comparison isolates the contribution of coherence without modifying the population kinetics. Dephasing also changes the entropy and hence, at positive temperature, the free energy of the preparation.

One-axis twisting (OAT) provides a different comparison. For dimensionless twisting angle $\mu$, define $\ket{\psi_{\rm OAT}(\mu)}=e^{-i\mu J_z^2}\ket{\theta,\varphi}$. Twisting changes relative Dicke phases and can generate spin squeezing and multipartite entanglement~\cite{KitagawaUeda1993,Ma2011,Leroux2010,Bohnet2016,Song2019}. Unlike dephasing, it preserves purity as well as the populations and mean energy. The parent CSS and its twisted image thus also have identical free energies and initial trace distances to the Gibbs state, which commutes with the twisting unitary.

\section{How the initial preparation changes population relaxation}
\label{sec:small-ladders}

At zero temperature the downward transitions visited by a preparation are fixed by its initial support. An interior or upper slow transition can be absent from the entire relaxation path, while a slow transition immediately above the ground state cannot be avoided by any excited population. The smallest ladders illustrate how the interaction and reservoir response select between these possibilities.

\subsection{How the reservoir selects the slow transition}
\label{subsec:rate-selection}

For $N=2$ there are only two downward transitions,
\[
\ket{2}\rightarrow\ket{1},
\qquad
\ket{1}\rightarrow\ket{0},
\]
and both have the same Dicke factor, $k(N-k+1)=2$.  Their relative rates are therefore determined entirely by the reservoir response at
\begin{equation*}
	\Omega_1=\omega-\frac{\chi}{2},
	\qquad
	\Omega_2=\omega+\frac{\chi}{2},
\end{equation*}
so that
\begin{equation*}
	d_1=2G(+\Omega_1),
	\qquad
	d_2=2G(+\Omega_2).
\end{equation*}
A flat reservoir gives $d_1=d_2$ even when $\chi\neq0$: the interaction changes the transition frequencies but not the population-rate ordering. A dispersive reservoir converts the same frequency shift into unequal rates.

A smooth dispersive downward response used throughout the reference calculations is
\begin{equation}
    \frac{G(+\Omega)}{\gamma}=\exp\!\left[2\left(\frac{\Omega}{\omega}-1\right)\right],
    \label{eq:fullstate-reference-bath}
\end{equation}
where $\gamma$ sets the dissipative rate scale.

The two rates then become
\begin{equation*}
	\frac{d_1}{\gamma}=2e^{-\chi/\omega},
	\qquad
	\frac{d_2}{\gamma}=2e^{\chi/\omega}.
\end{equation*}
The downward transition $\ket{2}\to\ket{1}$ is slower for $\chi<0$, whereas $\ket{1}\to\ket{0}$ is slower for $\chi>0$. At zero temperature this immediately distinguishes preparations. Population starting in $\ket{1}$ never uses the upper transition, while population starting in $\ket{2}$ must traverse both edges. Thus, when the upper edge is slow, the two preparations can relax on markedly different timescales even though they evolve under the same generator.

The two-spin ladder isolates the role of reservoir dispersion because its two collective transition matrix elements are equal. With three spins the matrix elements are no longer equal, allowing the reservoir response to compete directly with the intrinsic Dicke-rate hierarchy. For $N=3$ the Dicke factors are
\[
(C_1,C_2,C_3)=(3,4,3).
\]
With a flat reservoir the middle transition is therefore faster than the two outer ones. Sufficient spectral suppression at the middle frequency can nevertheless overcome its larger collective factor and make the central transition the slowest.

The three transition frequencies are
\begin{equation*}
	\Omega_1=\omega-\frac{2\chi}{3},
	\qquad
	\Omega_2=\omega,
	\qquad
	\Omega_3=\omega+\frac{2\chi}{3}.
\end{equation*}
The central edge is strictly the slowest when
\begin{equation*}
	4G(+\Omega_2)
	<
	3G(+\Omega_1) \ \mathrm{ and } \
	4G(+\Omega_2)
	<
	3G(+\Omega_3).
\end{equation*}
Equalities mark rate degeneracies.

As an explicit example, take $\chi/\omega=0.45$, for which
$\Omega_k/\omega=(0.7,1.0,1.3)$, and a Gaussian notch in an otherwise flat downward response
\[
\frac{G(+\Omega)}{\gamma}
=
1-0.92
\exp\!\left[-\frac{(\Omega-\omega)^2}{2(0.09\omega)^2}\right].
\]
The rates are then approximately
\begin{equation*}
	(d_1,d_2,d_3)/\gamma
	\simeq
	(2.99,0.32,2.99),
\end{equation*}
so the central transition becomes the slowest despite having the largest Dicke factor. A preparation at level $k=1$ avoids this slow step, while preparations above it must traverse it.

\subsection{Repeated rates and generalized relaxation for $N=4$}
\label{subsec:n4-jordan}

A different effect appears for $N=4$. At zero temperature, $\chi=0$, and with a flat positive-frequency reservoir, the downward rates are
\begin{equation}
	(d_1,d_2,d_3,d_4)/\gamma
	=
	(4,6,6,4).
	\label{eq:n4-flat-rates}
\end{equation}
The reflected rates in the flat Dicke cascade give rise to size-two Jordan blocks, as established in exact treatments of collective emission~\cite{Lee1977,Lee1977II,HolzingerDicke2026}. For the four-spin example the blocks occur at $4\gamma$ and $6\gamma$. Their generalized modes produce terms proportional to $t e^{-4\gamma t}$ and $t e^{-6\gamma t}$~\cite{MaEdelman1998,Welters2011,Zhou2023,Chatterjee2024}. Which terms occur depends on the preparation: the top Dicke state excites both generalized components, whereas the $k=3$ state excites no generalized $4\gamma$ component.

The interaction separates the reflected frequencies according to $\Omega_k=\omega+\chi(2k-5)/4$, but the reflected rates split only when the downward response takes different values at the shifted frequencies. For a smooth $G$, with $G'(\omega)$ denoting the derivative with respect to frequency evaluated at $\omega$,
\begin{align}
	d_1-d_4
	&=
	-6\chi\,G'(\omega)+O(\chi^3),
	\label{eq:n4-split-outer}\\
	d_2-d_3
	&=
	-3\chi\,G'(\omega)+O(\chi^3).
	\label{eq:n4-split-inner}
\end{align}
The linear splitting is controlled by the product $\chi G'(\omega)$, not by the interaction alone. A flat response preserves both degeneracies exactly. If the linear coefficient vanishes, the first nonzero odd Taylor coefficient determines the leading splitting, when such a coefficient exists.

Appendix~\ref{app:small-ladder-generators} gives the corresponding exact population evolution and reflected-rate expansion. At positive temperature, detailed balance and positive neighboring rates make the population generator similar to a real symmetric tridiagonal matrix with simple eigenvalues. The defective population spectrum is therefore a property of the directed cascade, not of the connected thermal ladder.

\subsection{Support below a slow transition at zero temperature}
\label{subsec:support-rule}

At zero temperature each downward step is a waiting process with a fixed rate $d_k$. From level $m$, the time $T_m$ to reach the ground state is the sum of independent exponential waiting times on the downward edges,
\begin{equation}
  \begin{aligned}
    T_m &=\sum_{k=1}^{m}X_k,\qquad X_k\sim\operatorname{exp}(d_k),\\
    \mathbb{E}[T_m]&=\sum_{k=1}^{m}\frac{1}{d_k},
  \end{aligned}
  \label{eq:first-passage-time}
\end{equation}

Here $T_0=0$. Since the ground state is absorbing, the trace distance of a diagonal preparation equals the survival probability outside it,
\begin{equation}
  D_{\rm tr}(t)=1-p_0(t)
  =\sum_{m=0}^{N}p_m(0)\Pr(T_m>t),
  \label{eq:first-passage-distance}
\end{equation}
where $\Pr(T_m>t)$ is the probability that the system, initially prepared in level $m$, has not yet reached the ground state by time $t$.
Boundary slowdowns in absorbing birth--death processes can control their absorption-time statistics~\cite{HathcockStrogatz2022}. The interacting ladder can differ from a boundary-dominated cascade because the reservoir can select a slow interior transition. In the three-spin example above, the central step contributes approximately $3.125/\gamma$ to the mean absorption time whenever it is traversed. The mean times from levels one, two and three are about $0.334/\gamma$, $3.46/\gamma$ and $3.79/\gamma$, respectively.

Let
\[d_* = \min_{1\le k\le N}d_k\]
and let $b_{\min}$ be the lowest edge attaining this rate, $b_{\min}=\min\{k:d_k=d_*\}$. Every trajectory starting at or above $b_{\min}$ must traverse at least one globally slowest edge. A diagonal preparation excludes all such waiting times precisely when
\begin{equation*}
  p_k(0)=0 \qquad \text{for all } k\ge b_{\min} .
\end{equation*}
Any positive population on or above $b_{\min}$ produces a nonzero survival tail with decay exponent $d_*$, since the survival probability includes that slow waiting time. Conversely, a nonstationary preparation entirely below $b_{\min}$ has only faster accessible decay rates. Repeated rates can change polynomial prefactors without changing this exponent. This support condition avoids a slow transition rather than canceling its contribution through a sum of signed modal amplitudes.

Mpemba inversions are known for suitably chosen diagonal preparations in the noninteracting Dicke ladder under collective spontaneous emission~\cite{SantosDicke2026}. Support avoidance alone, however, does not establish a strict inversion: all pure excited Dicke states start at unit trace distance from the ground state, and their absorption times are stochastically ordered by initial excitation number. Initial distance ordering must therefore be checked separately from the accessible decay rates.

The physical distinction between zero- and positive-temperature relaxation is illustrated in Fig.~\ref{fig:conceptual-roadmap}(b). In the absence of thermal absorption, a preparation supported below the slow sector cannot populate the levels above it, and its relaxation is governed exclusively by the accessible downward transitions. At positive temperature, the upward transitions, indicated by the red dashed arrows, restore connectivity across the ladder. Consequently, restricting the initial population to the fast sector no longer excludes the slow transitions from the subsequent evolution. Hence, reaching the ground state is then no longer equivalent to remaining there, and Eq.~\eqref{eq:first-passage-distance} no longer describes thermal relaxation. Suppressing the slowest population contribution then requires a cancellation of its modal amplitude rather than the exclusion of a relaxation path~\cite{LuRaz2017,Klich2019,Avitan2026,GelbwaserKlimovsky2026}. The change in thermal connectivity therefore modifies the conditions imposed on the initial preparation without requiring the removal of any physical transition. Latter, in Section~\ref{sec:thermal-reconnection}, we will detail how the corresponding cancellation set contracts upon cooling and when its limit differs from the zero-temperature support set.

%At positive temperature the upward rates reopen paths across the slow transition. Reaching the ground state is then no longer equivalent to remaining there, and Eq.~\eqref{eq:first-passage-distance} no longer describes thermal relaxation. Eliminating the slowest population contribution requires a spectral cancellation instead \cite{LuRaz2017,Klich2019,Avitan2026,GelbwaserKlimovsky2026}. Section~\ref{sec:thermal-reconnection} establishes how this cancellation set contracts on cooling and when its limit differs from the zero-temperature support set.

\section{From population relaxation to full-state dynamics}
\label{sec:full-state}

The population spectrum and the coherence spectrum jointly determine the relaxation of a quantum state. Resolving the interaction-shifted transition frequencies separates these sectors and permits an exact characterization of the decay exponent supported by an arbitrary preparation.

\subsection{Resolved coherence dynamics}
\label{subsec:resolved-coherence}

The independently resolved edge channels of Sec.~\ref{subsec:reservoir-resolution} make each Dicke-basis coherence an independent decay mode.

In the nondegenerate resolved regime, the adjacent Dicke transitions are represented by
\begin{align*}
  A_k^-=\sqrt{C_k}\,\ket{k-1}\bra{k},
  \qquad A_k^+=(A_k^-)^\dagger,
\end{align*}
and the secular global generator is
\begin{equation}
\begin{split}
  \mathcal{L}_{\rm res}\rho={}&-i[H+H_{\rm LS},\rho] \\
  &+\sum_{k=1}^{N}\left[
  G(+\Omega_k)\Diss[A_k^-]\rho
  +G(-\Omega_k)\Diss[A_k^+]\rho
  \right],
\end{split}
  \label{eq:resolved-liouvillian}
\end{equation}
where $\Diss[X]\rho=X\rho X^\dagger-\{X^\dagger X,\rho\}/2$. The Lamb-shift Hamiltonian is diagonal in the resolved Dicke basis,
\begin{equation*}
    H_{\rm LS}=\sum_{k=0}^{N}\Delta_k^{\mathrm{LS}}\ket{k}\!\bra{k},
\end{equation*}
where $\Delta_k^{\mathrm{LS}}$ denotes the reservoir-induced energy shift
of level $k$. The diagonal Hamiltonian evolution commutes with the dissipative semigroup and leaves the Gibbs state invariant; the Lamb shifts consequently change coherence frequencies without changing populations, coherence decay rates or trace-distance relaxation. Thermal detailed balance gives $G(-\Omega_k)=e^{-\beta\Omega_k}G(+\Omega_k)$. Equation~\eqref{eq:resolved-liouvillian} therefore reproduces the population rates $d_k=C_kG(+\Omega_k)$ and $u_{k-1}=C_kG(-\Omega_k)$ introduced in Sec.~\ref{subsec:collective-ladder}.

Let $d_0=0$ and $u_N=0$, and define the total escape rate from Dicke level $k$ as $R_k=d_k+u_k$.  For $k\neq l$, the off-diagonal operator $\ket{k}\!\bra{l}$ is an exact eigenoperator of the resolved generator,
\begin{equation*}
  \mathcal{L}_{\rm res}\bigl(\ket{k}\!\bra{l}\bigr)
  =
  \left[-\frac{R_k+R_l}{2}-i\nu_{kl}\right]
  \ket{k}\!\bra{l},
\end{equation*}
where $\nu_{kl}=E_k-E_l+(H_{\rm LS})_{kk}-(H_{\rm LS})_{ll}$. Each Dicke coherence therefore decays at
\begin{equation*}
  \Gamma_{kl}=\frac{R_k+R_l}{2}.
\end{equation*}
The same expression applies to engineered independent edge channels, but not to the exactly degenerate collective channel, where several Dicke transitions enter the same jump operator.

Dephasing gives a direct relation between population relaxation and full-state relaxation. It leaves the Gibbs state unchanged and cannot increase trace distance, so
\begin{equation*}
  D_{\rm tr}[\rho(t),\rho_\beta]
  \ge
  \frac12\sum_{k=0}^{N}|p_k(t)-\pi_k|.
\end{equation*}
The supported population and coherence rates determine the full-state exponent. At positive temperature, denote by $\mu_{\rm p}$ the smallest population decay rate with nonzero amplitude and by $\Gamma_{\rm c}$ the smallest $\Gamma_{kl}$ for which $\rho_{kl}(0)\ne0$, with an infinite rate assigned to an absent sector. For a nonstationary state in the resolved model, the asymptotic trace-distance exponent is exactly
\begin{equation}
  \mu_{\rm asym}=\min(\mu_{\rm p},\Gamma_{\rm c}).
  \label{eq:resolved-fullstate-exponent}
\end{equation}
The dephased state and any supported matrix element furnish lower bounds on the trace norm, while the sum of the norms of the supported modal contributions furnishes an upper bound with the same decay exponent. 

Figure~\ref{fig:conceptual-roadmap}(c) illustrates the physical consequences of this competition. A CSS and its dephased counterpart with identical Dicke populations suppress the same population contribution when $a_1=0$, as indicated by the crosses, denoting cancellation of a population eigenmode rather than suppression of an individual Dicke transition. For nonstationary populations, the remaining population relaxation is governed by a faster rate $\mu_p>\lambda_1$, represented by the orange wavy arrows. However, the coherent preparation retains off-diagonal contributions whose slowest supported decay rate is $\Gamma_c$, represented by the yellow wavy arrow. These contributions originate from the same dissipative dynamics but are absent from the dephased preparation.

The two preparations can therefore exhibit identical population relaxation while approaching the stationary quantum state with different asymptotic exponents. The dephased state relaxes with $\mu_{\rm asym}=\mu_p$, whereas the coherent state is governed by $\mu_{\rm asym}=\min(\mu_p,\Gamma_c)$. When $\Gamma_c\leq\lambda_1$, population-mode cancellation does not accelerate the full-state relaxation beyond the first population decay rate. In the intermediate regime $\lambda_1<\Gamma_c<\mu_p$, the relaxation is accelerated but remains coherence limited. Only when $\Gamma_c\geq\mu_p$ does the coherent preparation attain the dephased decay exponent. Thus, the acceleration relative to the full Liouvillian gap instead requires elimination of every mode at that gap, as in general quantum-Mpemba analyses and experimental removal of slow coherence~\cite{Carollo2021,Moroder2024,NavaEgger2024,ZhangStrong2025,Zhan2026Coherence}.

At zero temperature this competition has a simple interpretation. Since $R_0=0$, a coherence between the ground state and level $k$ decays at $d_k/2$. A coherent preparation can therefore retain a tail that is slower than the population transfer associated with the same edge. Finite temperature changes the escape rates through the reverse transitions, while the interaction changes the frequencies at which the bath is sampled. Their competition determines whether the late-time dynamics is population limited or coherence limited.

\subsection{Temperature and reservoir resolution select the full-state tail}
\label{subsec:full-state-benchmarks}
\begin{figure*}[t]
	\centering
	\includegraphics[width=\textwidth]{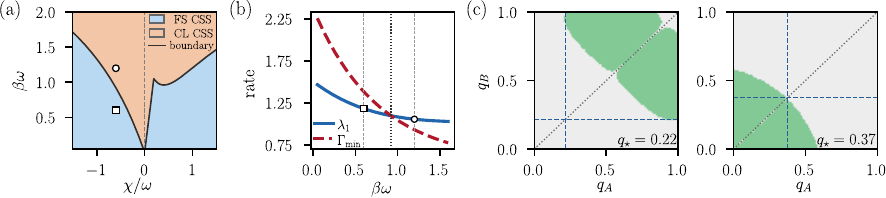}
	\caption{Population cancellation and full-state relaxation in the resolved $N=2$ ladder with the response of Eq.~\eqref{eq:fullstate-reference-bath}. (a) Full-state acceleration beyond $\lambda_1$ at $q=q_\star$ (blue, FS CSS) and coherence-limited decay with no such acceleration (orange, CL CSS). Their boundary is $\Gamma_{\min}=\lambda_1$. The vertical line at $\chi=0$ denotes exact degeneracy, where the collective jump $J_-$ replaces the resolved channels. (b) Population gap $\lambda_1$ and minimum coherence rate $\Gamma_{\min}$ at $\chi/\omega=-0.6$. The circle and square identify $\beta\omega=1.2$ and $0.6$, respectively, also marked in (a). (c) Finite-time trace-distance inversions (green) between CSS preparations parametrized by $q_A$ and $q_B$ at $\beta\omega=1.2$ (left) and $0.6$ (right). Dashed lines identify the population-cancellation conditions $q_A=q_\star$ and $q_B=q_\star$; the dotted diagonal denotes identical preparations.}
  \label{fig:fullstate-strong-map}
\end{figure*}

For the canceling CSS at positive temperature, $0<q_\star<1$ and every Dicke coherence is supported. Its coherence exponent is therefore
\begin{equation*}
    \Gamma_{\rm c}=\Gamma_{\min}\equiv\min_{k<l}\Gamma_{kl}.
\end{equation*}
Thermal absorption changes the competition between population and coherence decay even when the slowest population mode is canceled. The boundary $\Gamma_{\min}=\lambda_1$ separates preparations accelerated beyond the first population decay rate from those retaining an equally slow or slower coherence [Fig.~\ref{fig:fullstate-strong-map}(a)]. At $\chi/\omega=-0.6$, cooling from $\beta\omega=0.6$ to $1.2$ reverses the ordering of these rates [Fig.~\ref{fig:fullstate-strong-map}(b)]. At the higher temperature, cancellation eliminates the globally slowest decay contribution; at the lower temperature, a surviving coherence outlives the canceled population mode. Thus the same population-cancellation mechanism yields different full-state decay regimes as the temperature changes.

Finite-time trace-distance inversions are possible in both regimes, including pairs for which neither excitation probability equals $q_\star$. Cooling shifts the inversion region towards larger excitation probabilities for the two temperatures considered [Fig.~\ref{fig:fullstate-strong-map}(c)]. This dependence on the initial populations and coherences reflects the contribution of several decay modes over finite times, whereas the asymptotic exponent is determined by the slowest supported mode. The conditions for an inversion and for full-state asymptotic acceleration are therefore physically distinct.

The exact $N=2$ population eigenvalues and resolved coherence decay rates used in this comparison are collected in Appendix~\ref{app:small-ladder-generators}.

The exactly degenerate point has a different coherence structure even when its population dynamics agrees with the edge-resolved birth--death process. At $\chi=0$, all adjacent Bohr frequencies coincide and the secular global construction groups them into the collective jump $J_-$. For $N=2$, the CSS population cancellation remains well defined, but a slower collective coherence can still prevent full-state acceleration. For $N=4$ at zero temperature with the flat response and the bare degenerate Hamiltonian, the coherence sector with $|k-l|=2$ contains a size-two Jordan block at decay rate $5\gamma$ (Appendix~\ref{app:small-ladder-generators}).  Generic Dicke coherences are therefore no longer independent eigenoperators, and an excited generalized component can produce a $t e^{-5\gamma t}$ contribution. This is the coherence-sector counterpart of the repeated-rate population structure discussed in Sec.~\ref{subsec:n4-jordan}.

The resolved and exactly degenerate collective limits are both secular. Between them, neighboring Bohr frequencies become comparable in separation to dissipative linewidths, and cross-frequency terms can contribute~\cite{FarinaGiovannetti2019,Trushechkin2021,Potts2021,VaarantaCattaneo2026}. The spectral classification in Fig.~\ref{fig:fullstate-strong-map} applies to the resolved regime at nonzero splitting; the crossover requires a generator retaining the relevant cross-frequency terms.
\section{Geometry of population-mode cancellation}
\label{sec:general-formalism}

At positive temperature, absorption connects all Dicke levels. A restriction on initial support can no longer exclude a slow transition from the subsequent dynamics. The population relaxation can nevertheless lose its slowest exponential contribution if the preparation has zero overlap with the corresponding backward mode. The zero of this overlap defines a geometrical constraint on the probability simplex, whose intersection with experimentally accessible preparation families determines the available control.

\subsection{Slow-mode cancellation for an arbitrary ladder}
\label{subsec:finiteN-cancellation}

Let $L$ be the population generator, $\dot p=Lp$, with stationary populations $\pi_k=e^{-\beta E_k}/Z$. Detailed balance, $\pi_k d_k=\pi_{k-1}u_{k-1}$, makes this nearest-neighbor process reversible. Its spectral structure is that of a finite birth--death chain~\cite{KarlinMcGregor1959,KeilsonKester1977,Chen1996,LevinPeresWilmer2017}. The backward generator acts on arbitrary functions $f$ of the Dicke level as
\begin{equation*}
  (L^{\mathsf T}f)(k)
  =d_k[f(k-1)-f(k)]+u_k[f(k+1)-f(k)],
\end{equation*}
with the absent boundary terms omitted at $k=0$ and $k=N$. Because all neighboring thermal rates are positive, every level communicates with every other level; the chain is irreducible. Its symmetrized tridiagonal generator therefore has a simple real spectrum,
\begin{equation*}
  L^{\mathsf T}\phi_n=-\lambda_n\phi_n,
  \qquad
  0=\lambda_0<\lambda_1<\cdots<\lambda_N.
\end{equation*}
We choose $\phi_0=1$ and normalize the modes with the Gibbs-weighted inner product,
\begin{equation*}
  \langle\phi_m,\phi_n\rangle_\pi
  \equiv
  \sum_{k=0}^{N}\pi_k\phi_m(k)\phi_n(k)
  =\delta_{mn}.
\end{equation*}
Orthogonality to $\phi_0$ gives $\sum_k\pi_k\phi_n(k)=0$ for every nonstationary mode.

With this convention, the amplitude of mode $n$ in an initial population $p$ is $a_n(p)=p\cdot\phi_n=\sum_{k=0}^{N}p_k\phi_n(k)$. Writing the right mode component as $[r_n]_k=\pi_k\phi_n(k)$, the population deviation has the exact expansion
\[
  p(t)-\pi
  =
  \sum_{n=1}^{N}
  a_n(p)\,r_n e^{-\lambda_n t}.
\]
The condition $p\cdot\phi_1=0$ eliminates the first population contribution. Let $\Delta_N\equiv\{p_k\ge0,\ \sum_{k=0}^{N}p_k=1\}$ be the probability simplex. We denote the set of physical populations satisfying this condition by
\begin{equation}
  \mathcal M_\beta
  =
  \left\{p\in\Delta_N:\;p\cdot\phi_1=0\right\}.
  \label{eq:population-strong-hyperplane}
\end{equation}
The hyperplane passes through the interior Gibbs point $\pi$ and separates preparations with opposite signs of the slow population amplitude. For $N\ge2$, its intersection with the simplex has dimension $N-1$. A nonstationary distribution on this slice decays with an exponent strictly greater than $\lambda_1$, whereas $\pi$ has no relaxation transient. The slice is the population realization of the established spectral cancellation criterion~\cite{Klich2019,Carollo2021,Teza2026}; a strong Mpemba inversion additionally requires a reference with nonzero slow amplitude and smaller initial distance.

For a coherent preparation, the population condition must be supplemented by the coherence decay rates of Sec.~\ref{sec:full-state}. With $c_{kl}\equiv\langle k|\rho(0)|l\rangle$, the supported asymptotic rate is
\begin{equation*}
  \mu_{\rm asym}
  =
  \min\!\left(
    \{\lambda_n:a_n(p)\neq0\}
    \cup
    \{\Gamma_{kl}:k<l,\ c_{kl}\neq0\}
  \right),
\end{equation*}
for a nonstationary state in the frequency-resolved secular model, where the population index runs from $1$ to $N$. Cancellation of $a_1$ alone does not remove an independently supported coherence. The grouped generator retains the population condition but has a different coherence spectrum (Sec.~\ref{sec:full-state}).

\subsection{Spin-coherent realization}
\label{subsec:css-cancellation}

For a spin-coherent state, the Dicke populations form a binomial distribution,
\begin{equation*}
  p_k(q)
  =\binom Nk q^k(1-q)^{N-k},
  \qquad 0\le q\le1,
\end{equation*}
so the amplitude of the slowest population mode becomes
\begin{equation}
  F_N(q)
  \equiv
  \sum_{k=0}^{N}
  \binom Nk q^k(1-q)^{N-k}\phi_1(k).
  \label{eq:css-cancellation}
\end{equation}
The first nonconstant eigenfunction of a finite irreducible birth--death chain can be chosen strictly increasing along the ladder, a standard oscillation property of these one-dimensional reversible processes~\cite{KarlinMcGregor1959,KeilsonKester1977,Chen1996}. Differentiating Eq.~\eqref{eq:css-cancellation} gives
\begin{align*}
  F_N'(q)
  &=N\sum_{k=0}^{N-1}
  \binom{N-1}{k}q^k(1-q)^{N-1-k}\\
  &\quad\times\big[\phi_1(k+1)-\phi_1(k)\big].
\end{align*}
Strict monotonicity of $\phi_1$ makes $F_N'(q)>0$ in the interior of the interval. Its zero Gibbs mean gives $F_N(0)=\phi_1(0)<0$ and $F_N(1)=\phi_1(N)>0$. Hence there is a unique root $q_\star\in(0,1)$ of Eq.~\eqref{eq:css-cancellation}, independent of the azimuthal phase. At fixed generator this selects a unique excitation probability, not a unique pure state. For $N=1$ the only canceling population is the stationary one; for $N\ge2$ the cancellation slice also contains nonstationary distributions.

Unlike a preparation confined below a slow edge, the CSS at $q_\star$ populates the entire ladder. Cancellation arises from the signed values of $\phi_1(k)$ rather than from the exclusion of any transition. The interaction and reservoir response determine the backward mode and thus the selected excitation probability. The restriction on this probability imposed by cooling is derived in Sec.~\ref{sec:thermal-reconnection}.

The monotonicity of $\phi_1$ also limits preparation by temperature alone. For the Gibbs family $\pi(\beta_i)$, with the bath generator held at inverse temperature $\beta$, the amplitude obeys
\begin{equation*}
  \frac{d a_1[\pi(\beta_i)]}{d\beta_i}
  =-\operatorname{Cov}_{\pi(\beta_i)}(E,\phi_1)<0.
\end{equation*}
The strict sign follows because both the ordered energies and $\phi_1$ increase with excitation number. Since $a_1[\pi(\beta)]=0$, no Gibbs preparation at a different finite inverse temperature cancels the first population mode. A collective rotation therefore selects a unique binomial distribution on the cancellation slice, whereas varying the initial Gibbs temperature reaches that slice only at equilibrium. The distinction concerns exact mode cancellation, rather than the existence of finite-time crossings between Gibbs preparations.

\begin{figure*}[t]
  \centering
  \includegraphics[width=\textwidth]{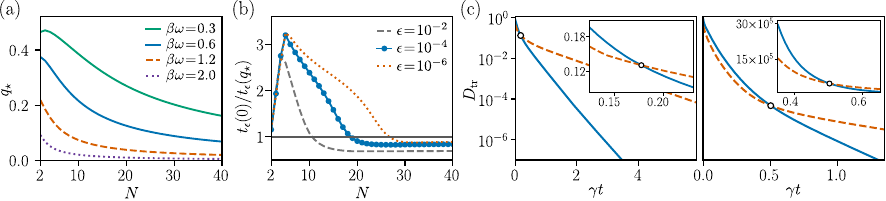}
  \caption{Finite-size dependence of cancellation and full-state equilibration in the resolved ladder at $\chi/\omega=-0.6$ with the reservoir of Eq.~\eqref{eq:fullstate-reference-bath}. (a) CSS cancellation probability $q_\star$ as a function of $N$ for the four indicated inverse temperatures. (b) Settling-time ratio $t_\epsilon(0)/t_\epsilon(q_\star)$ at $\beta\omega=0.6$ for the indicated target trace distances. Values above unity denote an operational advantage of cancellation. (c) Trace-distance relaxation at $N=5$ (left) and $N=20$ (right) at the same temperature, for $q=q_\star$ (solid blue) and $q=0$ (dashed orange). Circles and insets identify the crossing regions; the right inset uses a distance scale rescaled by $10^5$. Both preparations evolve under the same generator at each size.}
  \label{fig:finite-n-css}
\end{figure*}

Cooling shifts the cancellation probability towards the ground-state preparation at each finite size, in agreement with the contraction derived in Sec.~\ref{sec:thermal-reconnection}. Increasing the size, however, can reduce the fraction of excited spins while increasing their total number. At $\beta\omega=0.6$, $q_\star$ decreases from $0.314$ at $N=5$ to $0.125$ at $N=20$, whereas $Nq_\star$ increases from $1.57$ to $2.50$ [Fig.~\ref{fig:finite-n-css}(a)]. The smaller excitation fraction therefore does not imply a preparation closer to the ground state. For the negative interaction considered here, the upper transitions sample lower frequencies, and the increasing reservoir response makes the uppermost downward rate smaller than the lowest one. The cancellation probability follows from the resulting backward eigenfunction and its overlap with the binomial distribution, rather than from a fixed excitation fraction or mean excitation number.

The rate of the accelerated tail alone does not determine how soon a preparation reaches a specified distance from equilibrium. Let $\rho_q(t)$ be the state evolved from a pure CSS with excitation probability $q$, and define the settling time by
\begin{equation}
  t_\epsilon(q)=\inf\{t\geq0:\;D_{\rm tr}[\rho_q(t),\rho_\beta]\leq\epsilon\}.
  \label{eq:css-settling-time}
\end{equation}
Contractivity ensures that the trace distance to the stationary state does not exceed $\epsilon$ once this threshold is reached. At $\beta\omega=0.6$, both $\Gamma_{\min}=\min_{k<l}\Gamma_{kl}$ and $\lambda_2$ exceed $\lambda_1$ at every sampled size, so the cancellation CSS eliminates the slowest full-state decay throughout the investigated range. The surviving coherence modes set its asymptotic exponent for $2\leq N\leq5$, whereas the second population mode sets it for $6\leq N\leq40$. Despite this systematic spectral acceleration, the settling-time advantage is strongly size and threshold dependent. The ratio $t_\epsilon(0)/t_\epsilon(q_\star)$ reaches approximately $3.20$ and $3.25$ at $N=5$ for $\epsilon=10^{-4}$ and $10^{-6}$, respectively, and eventually falls below unity at larger sizes. A more stringent target distance extends the range of sizes for which cancellation is advantageous [Fig.~\ref{fig:finite-n-css}(b)].

The amplitude of the slow contribution in the reference preparation helps explain why its removal need not shorten the settling time. For the ground-state CSS, the population amplitude of the first mode is $a_1(\delta_0)=\phi_1(0)$, where $\delta_k$ denotes the population distribution
concentrated entirely on Dicke level $k$. Since the reference state is diagonal, its late-time trace distance has the form
\begin{equation*}
  D_{\rm tr}[\rho_0(t),\rho_\beta]\simeq
  \frac{1}{2}|\phi_1(0)|\sum_{k=0}^N\pi_k|\phi_1(k)|\,e^{-\lambda_1t}.
\end{equation*}
The coefficient of this exponential decreases from about $8.3\times10^{-2}$ at $N=5$ to $7.7\times10^{-5}$ at $N=20$. As the ladder grows, the equilibrium probability of highly excited states becomes small, and the slow redistribution of population involving the upper part of the ladder contributes progressively less to the relaxation of the ground-state preparation. The reference can then approach equilibrium predominantly through faster processes until very small trace distances are reached. The preparation that eliminates the slowest mode still has to lose its initial coherences and redistribute its initial populations.

The diminishing weight of the slow mode in the reference state pushes the inversion towards equilibrium. For $N=5$, the canceling CSS and ground-state reference start at trace distances of approximately $0.816$ and $0.454$, respectively, and exchange their ordering at $\gamma t\simeq0.177$ and $D_{\rm tr}\simeq0.130$. For $N=20$, the initial distance ordering is the same, but the crossing occurs at $D_{\rm tr}\simeq4.7\times10^{-5}$ [Fig.~\ref{fig:finite-n-css}(c)]. The ground-state preparation has by then already reached $10^{-4}$, whereas at $10^{-6}$ the canceling CSS is faster by a factor of approximately $1.87$. Thus a reduction of three orders of magnitude in the reference slow-mode amplitude moves the operational benefit of exact cancellation to much smaller distances from equilibrium. The operational gain from suppressing the slowest mode consequently depends on how much that mode contributes to the reference dynamics.

These comparisons describe individually resolved transitions at each finite $N$. Since their frequency separation is $2|\chi|/N$, increasing the size requires correspondingly weaker dissipative broadening to retain this description. A common rescaling of the thermal rates at a given size leaves $q_\star$ and the settling-time ratio unchanged, but changes the physical time needed to reach equilibrium. Section~\ref{sec:large-n} discusses the resolution condition and the crossover to collective, frequency-grouped decay.

\section{Finite-time tolerance to preparation errors}
\label{sec:robustness}
\begin{figure*}[t]
	\centering
	\includegraphics[width=\textwidth]{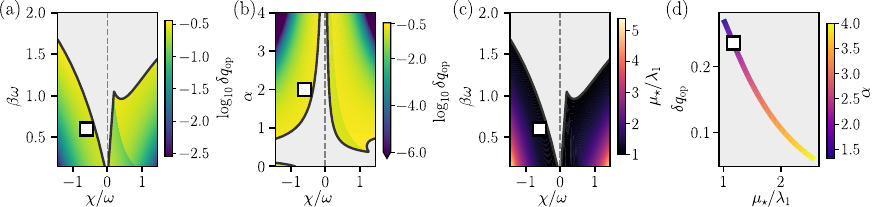}
	\caption{Preparation-error sensitivity and ideal full-state acceleration for the resolved $N=2$ ladder. (a) Leading-envelope tolerance $\log_{10}(\delta q_{\rm op})$ [Eq.~\eqref{eq:operational-tolerance}] over interaction and inverse temperature at spectral dispersion $\alpha=2$. (b) The same quantity over interaction and $\alpha$ at $\beta\omega=0.6$. (c) Ideal asymptotic rate ratio $\mu_\star/\lambda_1$ at $\alpha=2$. (d) Both quantities along $(\chi/\omega,\beta\omega)=(-0.6,0.6)$ as $\alpha$ varies. The white square denotes the reference parameters; grey regions lie outside the domain of the acceleration-based tolerance estimate.}
  \label{fig:robustness-atlas}
\end{figure*}

Exact population-mode cancellation is a constraint on the initial state, not a change of the generator. A small displacement $q=q_\star+\delta q$ restores the slow mode and can eventually obscure the acceleration. The relevant precision therefore depends on the time over which the fast decay is to be observed~\cite{MackinnonPaternostro2026,BeatoTeza2026,Taye2026}. For the reservoir family considered here,
\begin{equation*}
  G_{\alpha}(+\Omega)=\gamma\exp\!\left[\alpha\left(\frac{\Omega}{\omega}-1\right)\right],
\end{equation*}
where $\alpha$ controls the spectral dispersion and $\alpha=2$ gives Eq.~\eqref{eq:fullstate-reference-bath}.

With the CSS cancellation function defined in Sec.~\ref{subsec:css-cancellation}, the first population amplitude near the cancellation point is $a_1(q_\star+\delta q)=F_N'(q_\star)\,\delta q+O(\delta q^2)$.
The corresponding late-time contribution to the total-variation population distance, denoted $D_{\rm slow}(t)$, is therefore
\begin{equation*}
  D_{\rm slow}(t)
  \simeq
  S_1|\delta q|e^{-\lambda_1 t},
  \qquad
  S_1=\frac12\left|F_N'(q_\star)\right|\,\|r_1\|_1,
\end{equation*}
where $r_1=\operatorname{diag}(\pi_0,\ldots,\pi_N)\phi_1$ is the first right population mode and $\|r_1\|_1=\sum_k|r_1(k)|$ is its vector one-norm.  In the region of full-state acceleration beyond $\lambda_1$, the exact cancellation preparation has a faster late-time trace-distance envelope, denoted $D_\star(t)$,
\begin{equation*}
  D_\star(t)
  \simeq
  A_\star e^{-\mu_\star t},
  \qquad
  \mu_\star>\lambda_1,
\end{equation*}
with $\mu_\star$ the slowest full-state decay rate that remains supported at $q_\star$ and $A_\star$ its trace-distance amplitude.  Equating these leading envelopes gives an estimate of the error at which the restored contribution becomes comparable to the ideal tail at time $t_{\rm obs}$,
\begin{equation}
  |\delta q|_{\rm tol}(t_{\rm obs})
  =
  \frac{A_\star}{S_1}
  \exp[-(\mu_\star-\lambda_1)t_{\rm obs}],
  \label{eq:robustness-time-dependent}
\end{equation}
The estimate assumes a small error within $0\le q_\star+\delta q\le1$, nonzero leading amplitudes, and times for which the leading terms dominate. In the resolved model the diagonal Hamiltonian generates a unitary that commutes with the Gibbs state, so it does not change the trace-norm amplitude of the surviving modes. The difference $\mu_\star-\lambda_1$ controls the exponential tightening of the required preparation accuracy with observation time, while $A_\star/S_1$ sets its amplitude scale. This leading-envelope estimate concerns the visibility of accelerated decay, not the settling-time ordering at a prescribed threshold.

A common dimensionless observation window is obtained by choosing $t_{\rm ref}=1/\lambda_1$, one lifetime of the canceled mode. The corresponding leading-envelope tolerance is
\begin{equation}
  \delta q_{\rm op}
  =
  \frac{A_\star}{S_1}
  \exp\!\left[-\left(\frac{\mu_\star}{\lambda_1}-1\right)\right].
  \label{eq:operational-tolerance}
\end{equation}

The spectral acceleration does not by itself determine the sensitivity to preparation errors. Within the regime of full-state acceleration, the estimated tolerance spans approximately two orders of magnitude as the interaction and temperature vary. Reservoir dispersion modifies the amplitude ratio $A_\star/S_1$ and the rate ratio $\mu_\star/\lambda_1$, providing additional control over the tolerance even at fixed temperature [Fig.~\ref{fig:robustness-atlas}(a,b)]. For the reservoir family considered here, a larger separation of decay rates can come at the expense of preparation tolerance. This competition is particularly pronounced at $(\chi/\omega,\beta\omega)=(-0.6,0.6)$, where increasing $\alpha$ enhances the ideal acceleration while reducing the estimated tolerance [Fig.~\ref{fig:robustness-atlas}(c,d)]. A faster ideal decay can make the restored slow contribution dominant sooner, requiring more precise cancellation. The dependence on the amplitude ratio prevents this trend from being a universal relation between acceleration and tolerance. The estimate at $1/\lambda_1$ compares preparations on a common dimensionless scale but does not establish that the asymptotic regime has already been reached.

Equations~\eqref{eq:robustness-time-dependent} and~\eqref{eq:operational-tolerance} quantify sensitivity to errors in the CSS population parameter. Other imperfections, such as Hamiltonian uncertainty, environmental dephasing and bath-calibration errors, can change the generator itself. In particular, loss of spectral resolution changes the coherence dynamics entering $\mu_\star$: exact degeneracy gives a grouped jump, while the quasi-degenerate crossover requires the corresponding cross-frequency terms.

\section{Energy ordering and preparation geometry}
\label{sec:energy-crossing}

The mean energy probes the populations but not the Dicke coherences. Its late-time behavior nevertheless provides direct information about the first population mode, while its finite-time ordering depends on the amplitudes of all modes visible to the energy. This distinction connects energy inversions and exact spectral cancellation~\cite{LuRaz2017,Klich2019,Teza2026}.

For a diagonal preparation $p$, let $\rho_p(t)$ denote the density matrix evolved from that initial population distribution.  Its energy excess, defined in Eq.~\eqref{eq:mean energy excess}, has the exact modal expansion
\begin{equation*}
  \Delta E_p(t)
  =\sum_{n=1}^{N}a_n(p)\,\epsilon_n e^{-\lambda_n t},
\end{equation*}
where, with the normalization of Sec.~\ref{sec:general-formalism},
\begin{equation*}
  \epsilon_n
  =\sum_{k=0}^{N}E_k r_n(k)
  =\sum_{k=0}^{N}\pi_k E_k\phi_n(k)
  \equiv \langle E,\phi_n\rangle_\pi.
\end{equation*}
The preparation enters through $a_n(p)=p\cdot\phi_n$, while $\epsilon_n$ specifies how strongly the energy observable sees the same mode.

For positive adjacent gaps, both $E_k$ and the first nonconstant backward eigenfunction $\phi_1(k)$ are strictly increasing along the ladder. Since $\phi_1$ has zero Gibbs-weighted mean, the energy coefficient of the slowest mode is strictly positive. Writing $\operatorname{Cov}_\pi$ for covariance with respect to the Gibbs weights $\pi$,
\begin{align*}
  \epsilon_1
  &=\operatorname{Cov}_\pi(E,\phi_1) \nonumber\\
  &=\frac12\sum_{i,j=0}^{N}\pi_i\pi_j
  (E_i-E_j)\bigl[\phi_1(i)-\phi_1(j)\bigr]
  >0.
\end{align*}
This fixes the late-time sign of an energy difference.
Let $\bar{E}_X(t)\equiv\operatorname{Tr}[H\rho_X(t)]$
denote the mean energy of preparation $X$, with
$X\in\{A,B\}$. If two preparations satisfy
\begin{equation}
  \bar{E}_A(0)>\bar{E}_B(0),
  \qquad
  a_1(A)<a_1(B),
  \label{eq:energy-crossing-sufficient}
\end{equation}
then $\bar{E}_A(t)-\bar{E}_B(t)$ starts positive
but is asymptotically negative. Continuity therefore guarantees at least one finite-time energy crossing. Faster modes can shift the crossing or generate additional ones, but they cannot remove the sign change implied by Eq.~\eqref{eq:energy-crossing-sufficient}. This is a sufficient criterion; additional crossings can occur outside it.  Strong population cancellation is the separate condition $a_1=0$. The criterion concerns signed energy ordering, not the absolute energy excess or trace distance. If the two slow amplitudes are equal, the first subsequent nonzero energy-mode difference determines the late-time sign instead.

\subsection{Preparation geometry at fixed energy}
\label{subsec:energy-geometry}

\begin{figure}[t]
	\centering
	\includegraphics[width=\columnwidth]{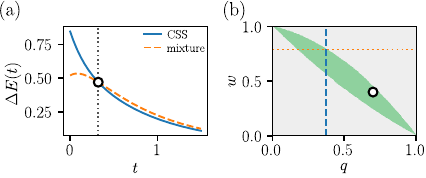}
	\caption{Energy inversions between CSSs and mixtures $\rho_{02}(w)=w\ket{0}\bra{0}+(1-w)\ket{2}\bra{2}$ at $N=2$, $\chi/\omega=-0.6$ and $\beta\omega=0.6$, with the reservoir of Eq.~\eqref{eq:fullstate-reference-bath}. (a) Mean-energy excess for a CSS with $q=0.70$ and a mixture with $w=0.40$; the circle marks their finite-time crossing. (b) Region of energy inversions (green) in the $(q,w)$ plane. The circle identifies the preparation pair in (a), while dashed blue and dotted orange lines mark cancellation of the first population mode in the CSS and mixture families, respectively.}
  \label{fig:weak-mpemba}
\end{figure}

\begin{figure}[b]
	\centering
    \includegraphics[width=\columnwidth]{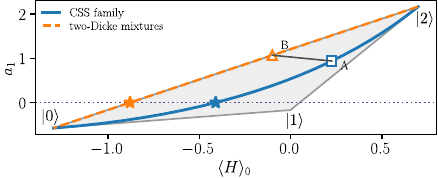}
	\caption{Geometry of the physical preparations in the $(\langle H\rangle_0,a_1)$ plane for the parameters and families of Fig.~\ref{fig:weak-mpemba}. The convex hull of the Dicke points contains all physical population distributions. Vertical slices give the possible slow-mode amplitudes at fixed energy, and the intersections with $a_1=0$ identify cancellation preparations (stars). The square and triangle locate the pair whose energy trajectories cross in Fig.~\ref{fig:weak-mpemba}(a).}
  \label{fig:energy-order}
\end{figure}

For an arbitrary diagonal preparation, the mean energy $\bar E=\sum_k p_k E_k$ and the first modal amplitude are linear functions of the populations,
\begin{equation*}
  (\bar E,a_1)
  =\sum_{k=0}^{N}p_k\bigl(E_k,\phi_1(k)\bigr).
\end{equation*}
For the interacting Hamiltonian the energy constraint can be written as
\begin{equation}
  \bar E=E_0+(\omega-\chi)\langle k\rangle+\frac{\chi}{N}\langle k^2\rangle,
  \label{eq:mean energy}
\end{equation}
where $\langle k\rangle=\sum_{k=0}^{N}kp_k$ and $\langle k^2\rangle=\sum_{k=0}^{N}k^2p_k$ are the first and second moments of the excitation-number distribution, respectively. The interaction couples the mean energy to both moments, so fixing the mean excitation number alone does not fix the energy. For example, the endpoint mixture $w\delta_0+(1-w)\delta_N$ has the same energy as $\delta_m$ for $x=m/N$ when its ground-state weight is
\begin{equation*}
  w=1-x+\frac{\chi}{\omega}x(1-x).
\end{equation*}
The weight lies in $[0,1]$ for the ordered ladder. The set of physically allowed pairs is exactly the convex hull of the Dicke points,
\begin{equation}
  \mathcal C=\operatorname{conv}\{(E_k,\phi_1(k)):0\leq k\leq N\}.
  \label{eq:energy-amplitude-hull}
\end{equation}  
At a fixed mean energy, the allowed slow-mode amplitudes are given by a vertical slice through this polygon. The extrema on such a slice are realized by distributions supported on at most two Dicke levels, because the feasible set is the simplex intersected by one additional linear energy constraint.

Mean energy would determine the slow-mode amplitude for every diagonal preparation only in the exceptional case in which all Dicke points are collinear, so that $\phi_1(k)=m_EE_k+b_E$ for some constants $m_E$ and $b_E$ and every $k=0,\ldots,N$.
When this affine relation fails, two states can have the same initial energy and different $a_1$. Energy is then not a complete coordinate for relaxation: equal-energy preparations can carry different amounts of the slow population mode and therefore approach equilibrium differently.

The spin-coherent family is more constrained.  If $q_A>q_B$, the corresponding binomial Dicke populations are stochastically ordered.  A one-dimensional birth--death semigroup preserves this order because nearest-neighbor trajectories cannot pass one another without meeting. The energy levels remain ordered when all adjacent gaps are positive \cite{KeilsonKester1977,LevinPeresWilmer2017}.  Consequently,
\begin{equation*}
  \langle H\rangle_{q_A}(t)
  \ge
  \langle H\rangle_{q_B}(t)
  \qquad (t\ge0),
\end{equation*}
so two CSS population preparations evolving under the same generator preserve their energy ordering.  A CSS can still cancel the slow population mode, and it can cross a preparation drawn from a different family.

The preservation of energy ordering within the CSS family does not extend to arbitrary pairs of preparations. For $q=0.70$ and $\rho_{02}(0.40)$, the CSS has the higher initial energy but the smaller first-mode amplitude, satisfying Eq.~\eqref{eq:energy-crossing-sufficient} and giving the crossing in Fig.~\ref{fig:weak-mpemba}(a). Both amplitudes are nonzero. The inversion region extends away from the two cancellation conditions [Fig.~\ref{fig:weak-mpemba}(b)], establishing that the relative amplitudes of slow modes suffice to reverse energy ordering without eliminating them.

The convex geometry specifies the preparation freedom responsible for these distinct relaxation phenomena. The CSS curve and the line segment of endpoint mixtures intersect $a_1=0$ at different energies [Fig.~\ref{fig:energy-order}]. More generally, the projection of $\mathcal C\cap\{a_1=0\}$ onto the energy axis gives the entire range of initial energies compatible with cancellation; a fixed-energy slice of $\mathcal C$ determines the admissible slow-mode amplitudes. The two preparation families sample different subsets of this geometry. In particular, the stochastic ordering of binomial populations preserves the energy ordering of CSSs, even though their full-state trace distances can invert [Fig.~\ref{fig:fullstate-strong-map}(c)]. The population geometry therefore constrains energy relaxation, while coherence provides an additional degree of freedom for full-state relaxation.

\section{Dissipative covariance and phase-controlled relaxation}
\label{sec:oat}

A CSS and its dephased counterpart carry identical population-mode amplitudes and mean energy. Since Dicke dephasing commutes with the resolved semigroup, contractivity gives
\begin{equation*}
  \begin{aligned}
  D_{\rm tr}(\rho_{\rm CSS}(t),\rho_\beta)
  &\ge D_{\rm tr}(\rho_{\rm deph}(t),\rho_\beta)\\
  &=D_{\rm TV}(p(t),\pi).
  \end{aligned}
\end{equation*}
Their difference isolates the contribution of coherence without modifying the population relaxation. A diagonal unitary provides a complementary comparison: it preserves not only the populations but also the magnitudes of the coherences and the initial trace distance. Its effect on relaxation is governed by a symmetry of the dissipative generator.

\subsection{One-axis twisting and resolved relaxation}

A diagonal phase transformation can change collective correlations without moving population between Dicke levels, providing a controlled test of phase sensitivity. Let $U_f=\exp[-if(J_z)]$ be any unitary diagonal in the Dicke basis. Since $H$, $H_{\rm LS}$, and $\rho_\beta$ are diagonal in the same basis, $U_f$ commutes with each of them. For every independently resolved edge,
\begin{equation*}
  U_f A_k^- U_f^\dagger
  =e^{-i[f(m_{k-1})-f(m_k)]}A_k^- ,
\end{equation*}
where $m_k=k-N/2$, and the reverse edge acquires the conjugate phase. Multiplying a Lindblad jump by a phase leaves its dissipator unchanged. The resolved generator is therefore covariant,
\begin{equation}
  \mathcal L_{\rm res}(U_f\rho U_f^\dagger)
  =U_f\mathcal L_{\rm res}(\rho)U_f^\dagger .
  \label{eq:oat-covariance}
\end{equation}
The covariance holds for arbitrary pure or mixed states and at any temperature within the independently edge-resolved Davies regime, and also for engineered sums of independent edge channels. Unitary invariance of the trace norm then gives the exact identity
\begin{equation}
  D_{\rm tr}\!\left(e^{t\mathcal L_{\rm res}}U_f\rho U_f^\dagger,\rho_\beta\right)
  =D_{\rm tr}\!\left(e^{t\mathcal L_{\rm res}}\rho,\rho_\beta\right),
  \qquad t\ge0 .
  \label{eq:oat-trace-distance-invariance}
\end{equation}

One-axis twisting (OAT), $U_{\rm OAT}=\exp(-i\mu J_z^2)$, is a particular diagonal phase transformation~\cite{KitagawaUeda1993,Leroux2010,Song2019}. It can modify transverse correlations and generate squeezing for suitable preparations and angles without changing the Dicke populations, energy or entropy. The invariance in Eq.~\eqref{eq:oat-trace-distance-invariance} is a property of the dissipative symmetry, independent of the squeezing or entanglement generated by the transformation; collective emission itself can admit separable descriptions~\cite{Rosario2025,Bassler2025}.

This invariance depends on the reservoir-resolution structure.  In the secular Davies construction, transitions with an exactly common Bohr frequency belong to the same frequency block~\cite{Davies1974,Davies1976,BreuerPetruccione}, with a grouped lowering operator of the form
\begin{equation*}
  A_-(\Omega)
  =\sum_{k:\,\Omega_k=\Omega}A_k^- .
\end{equation*}
A nonlinear $f(J_z)$ generally assigns different phases to the terms in this sum, so $U_fA_-(\Omega)U_f^\dagger$ is not a single phase multiple of $A_-(\Omega)$. The dissipative cross terms between edges can then break the resolved covariance and make relative phases visible to relaxation. Nearly degenerate transitions can likewise retain cross-frequency terms in a partial-secular or coarse-grained description. In that crossover the dynamics depend on the bath correlations and coarse-graining prescription, so the phase response must be evaluated from the corresponding nonsecular generator. Appendix~\ref{app:phase-control} gives the general covariance criterion for resolved and grouped dissipative blocks, while the corresponding frequency-resolution scale and its $N$ dependence are stated explicitly in Sec.~\ref{sec:large-n}.

\begin{figure}[t]
  \centering
  \includegraphics[width=\columnwidth]{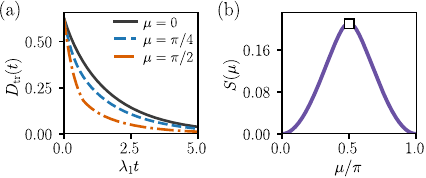}
  \caption{Phase sensitivity in the exactly degenerate collective channel. (a) Trace distance from the Gibbs state for a CSS and its OAT-transformed states, which have identical populations, energy and initial trace distance. (b) Sensitivity $S(\mu)=\max_t|D_\mu(t)-D_0(t)|$, where $D_\mu$ and $D_0$ are the trace distances for the twisted and untwisted preparations. The corresponding independently resolved generator gives $S(\mu)=0$ for all angles by Eq.~\eqref{eq:oat-trace-distance-invariance}. In both panels, we set $N=2$, $\chi=0$,
$\beta\omega=0.6$, and use a parent CSS with
$q=q_\star\simeq0.32$.}
  \label{fig:oat-sensitivity}
\end{figure}

Collective frequency grouping allows phase control of relaxation at fixed initial populations, energy and purity. In the $N=4$ exactly degenerate benchmark, selected twisting angles accelerate the relaxation from an otherwise identical initial trace distance [Fig.~\ref{fig:oat-sensitivity}(a)]. The sensitivity
\begin{equation*}
  S(\mu)=\max_t|D_\mu(t)-D_0(t)|
\end{equation*}
quantifies the maximum difference from the untwisted CSS over the relaxation. For the independently resolved generator, Eq.~\eqref{eq:oat-trace-distance-invariance} gives $S(\mu)=0$ for every angle. The collective generator instead exhibits a nonzero phase sensitivity for suitable angles [Fig.~\ref{fig:oat-sensitivity}(b)], with zeros also possible at nonzero angles satisfying the covariance condition. Since the populations follow identical trajectories, this response identifies relaxation controlled by coherence phases through the dissipative cross terms.

This phase control changes the relaxation history at fixed initial distance; it does not in itself constitute a strict Mpemba inversion. The covariance result applies to phase-only transformations diagonal in the Dicke basis.

\FloatBarrier

\section{Singular low-temperature preparation geometry}
\label{sec:thermal-reconnection}

Thermal connectivity changes the set of preparations that can eliminate the slowest population mode. At positive temperature this set is the intersection of a hyperplane with the probability simplex; its contraction upon cooling is controlled by the sign structure of the first backward eigenfunction. At fixed finite $N$, with positive adjacent gaps and finite positive limiting downward rates, $u_0\to0$ while the population gap approaches $d_*\equiv\min_k d_k(T=0)>0$. The lower-boundary eigenvalue equation,
\begin{equation*}
  u_0[\phi_1(1)-\phi_1(0)]=-\lambda_1\phi_1(0),
\end{equation*}
then forces $\phi_1(1)>0$ once $u_0<\lambda_1$. Since $\phi_1$ is strictly increasing and has zero Gibbs mean, $\phi_1(0)<0$ and every excited level has positive modal value at sufficiently low positive temperature. The ground-state population must compensate the excited-state contribution to cancel the mode.

The total excited-state weight is $D_{\rm TV}(p,\delta_0)=1-p_0$. For the cancellation set of Eq.~\eqref{eq:population-strong-hyperplane}, Appendix~\ref{app:finite-temperature-geometry} establishes, for $u_0<\lambda_1$, the exact maximum
\begin{equation}
  R_\beta
  \equiv
  \sup_{p\in\mathcal M_\beta}D_{\rm TV}(p,\delta_0)
  =\frac{u_0}{\lambda_1}.
  \label{eq:low-temperature-radius}
\end{equation}
The unique maximizing distribution is supported only on ground and first excited levels,
\begin{equation}
  p^\star=
  \left(1-\frac{u_0}{\lambda_1}\right)\delta_0
  +\frac{u_0}{\lambda_1}\delta_1.
  \label{eq:low-temperature-optimizer}
\end{equation}
Any population on a higher level contributes more to the slow mode per unit excited-state weight, leaving less room for excitation at exact cancellation. The result ties the extent of the cancellation set to the ratio of a local kinetic quantity, the first absorption rate, to a global spectral quantity, the population gap. Its generality follows from reversibility and nearest-neighbor connectivity, independently of the spin Hamiltonian. The interacting collective ladder determines the rate hierarchy that makes the zero-temperature comparison nontrivial.

With $u_0=d_1e^{-\beta\Omega_1}$ and $\lambda_1\to d_*$, the contraction has a definite asymptotic scale,
\begin{equation}
  R_\beta
  =\frac{d_1(T=0)}{d_*}e^{-\beta\Omega_1}[1+o(1)]
  \longrightarrow0.
  \label{eq:low-temperature-radius-scaling}
\end{equation}
This result holds even if several limiting downward rates attain the minimum. In particular the canceling CSS has $1-(1-q_\star)^N\le R_\beta$, so its excitation probability tends to zero at fixed $N$. For diagonal states the radius is also a trace-distance bound from the ground state. For coherent states with the same populations one instead has $D_{\rm tr}(\rho,\ket{0}\!\bra{0})\le\sqrt{1-p_0}$~\cite{FuchsVanDeGraaf1999}; the population exponent need not govern their relaxation.

At exactly zero temperature let $B=\{k:d_k(T=0)=d_*\}$ and $b_{\min}=\min B$. As shown in Sec.~\ref{subsec:support-rule}, excluding the slowest waiting times requires support strictly below $b_{\min}$. The zero-temperature avoidance set is the simplex face
\begin{equation}
  \mathcal F_0
  =\operatorname{conv}\{\delta_0,\delta_1,\ldots,\delta_{b_{\min}-1}\}.
  \label{eq:zero-temperature-support-face}
\end{equation}
Here $\operatorname{conv}$ denotes the convex hull. The radius in Eq.~\eqref{eq:low-temperature-radius-scaling} implies convergence of the positive-temperature cancellation sets to the ground-state vertex (in total-variation Hausdorff distance). If $b_{\min}>1$, the support face has positive dimension and
\begin{equation*}
  \lim_{\beta\to\infty}\mathcal M_\beta
  =\{\delta_0\}\ne\mathcal F_0.
\end{equation*}
For $b_{\min}=1$, the two sets coincide. Thus the singularity concerns which preparations eliminate the slowest population contribution, not the finite-time evolution itself. At fixed finite $N$, entrywise convergence of the rates gives $L_\beta\to L_0$ and $e^{tL_\beta}\to e^{tL_0}$ on every bounded time interval. The Gibbs populations also tend to $\delta_0$. Population relaxation at fixed finite time is continuous in this limit, even though the exact asymptotic preparation criterion changes.

  The change in accessible relaxation paths thus produces a singular asymptotic preparation criterion: even arbitrarily weak reverse rates can replace a finite support face by a cancellation set whose extent is fixed by $u_0/\lambda_1$.

\section{Large-$N$ scaling and spectral resolution}
\label{sec:large-n}

The independently resolved finite-$N$ dynamics above require neighboring Bohr frequencies to be distinguishable on the dissipative timescale. Their continuation to larger collective spins is controlled by two competing scalings: the familiar Dicke matrix elements enhance transition strengths~\cite{Dicke1954,GrossHaroche1982}, while the interaction-induced spacing between adjacent transition frequencies narrows. To separate these effects, consider an $N$-dependent reservoir response $G_N(\Omega)=N^{-\zeta}G_0(\Omega)$, where $\zeta$ parametrizes the size dependence of the downward rate response. We take $\chi$ fixed and assume that the $N$-independent envelope $G_0(\Omega)$ remains regular over the transition-frequency band of interest. Near either end of the ladder, $k=O(1)$ or $N-k=O(1)$, the collective factor $k(N-k+1)$ is $O(N)$, whereas for $k=xN$ with $0<x<1$ it is $O(N^2)$. The corresponding downward rates therefore scale as
\begin{equation}
  d_{\rm edge}=O(N^{1-\zeta}),
  \qquad
  d_{\rm bulk}=O(N^{2-\zeta}).
  \label{eq:large-n-rate-scaling}
\end{equation}
For a response that remains nonzero over the relevant band, the indicated powers describe the leading size dependence. Collectivity supplies the powers of $N$ in Eq.~\eqref{eq:large-n-rate-scaling}; whether the physical rates grow, remain finite, or decrease with system size depends on the chosen reservoir normalization. In particular, endpoint rates are $O(1)$ for $\zeta=1$, while bulk rates are $O(1)$ for $\zeta=2$.

The spectral spacing follows from the same extensive Hamiltonian scaling used throughout the paper. For fixed $\chi$, the neighboring-frequency separation is $|\Omega_{k+1}-\Omega_k|=2|\chi|/N$, so adjacent transitions become increasingly crowded even when the many-body interaction energy remains extensive. Keeping $|\Delta\Omega|$ finite by taking $\chi\propto N$ would instead make the $J_z^2$ contribution superextensive and would define a different large-$N$ family.

Let $\delta\Omega_{\rm res}(N)$ denote the effective frequency-resolution scale set by dissipative broadening and by the coarse-graining underlying the weak-coupling construction~\cite{FarinaGiovannetti2019,Trushechkin2021,Potts2021,VaarantaCattaneo2026}. Independent edge channels require the hierarchy
\begin{equation}
  \frac{2|\chi|}{N}\gg\delta\Omega_{\rm res}(N).
  \label{eq:large-n-resolution-condition}
\end{equation}
The resolved regime is therefore naturally a finite-size regime for fixed microscopic parameters. It can persist to mesoscopic $N$ when the system--bath coupling and reservoir spectrum are engineered so that Eq.~\eqref{eq:large-n-resolution-condition} remains parametrically satisfied, or within a different explicitly specified interaction scaling that preserves the same hierarchy. When the hierarchy fails, the secular approximation with independent edges is no longer controlled; exact grouping is justified only for degenerate frequencies with a common bath coupling, or in an explicitly derived unresolved-frequency limit. A finite separation comparable to the linewidth generally requires a generator retaining cross-frequency terms. For example, if linewidths scale as the escape rates and the bath response is regular and nonzero, global resolution at fixed $\chi$ requires the bulk rates $O(N^{2-\zeta})$ to be small compared with $O(N^{-1})$. A power-law choice $\zeta>3$ is sufficient for this rate hierarchy at large $N$; for a bottom window with $k=O(1)$ the analogous condition is $\zeta>2$. At the marginal powers the prefactors matter. These comparisons do not replace the weak-coupling and bath-memory conditions of the master-equation derivation.

Collective enhancement is thus not a universal prediction for the physical equilibration time. The size dependence of the CSS cancellation point and of the supported decay rates must refer to a specified family of generators; the normalization alone can rescale all times without changing population eigenfunctions. Macroscopic collective emission from highly excited states also probes a different occupation regime from the low-excitation limit considered next~\cite{Malz2022}.

\begin{table*}[t]
\caption{Comparison of the finite interacting Dicke ladder and the effective harmonic oscillator in the grouped low-excitation limit. The two columns distinguish local bosonic correspondence from properties of the global finite-ladder spectrum.}
\label{tab:dicke-qho-comparison}
\setlength{\tabcolsep}{7pt}
\begin{tabular}{@{}p{0.25\textwidth}p{0.34\textwidth}p{0.34\textwidth}@{}}
\toprule
\raggedright Feature & \raggedright Finite interacting Dicke ladder & \raggedright Harmonic-oscillator limit \tabularnewline
\midrule
\raggedright Spectrum & \raggedright Bounded, interaction-shifted ladder with generally distinct neighboring gaps & \raggedright Infinite equally spaced ladder with frequency $\omega_{\rm eff}$ \tabularnewline
\raggedright Dissipative channels & \raggedright Individual edges can be resolved when their frequency spacing exceeds the dissipative resolution scale & \raggedright Common coupling in the grouped low-excitation limit gives $a$ and $a^\dagger$ \tabularnewline
\raggedright First population cancellation & \raggedright $p\cdot\phi_1=0$, with $\phi_1$ set by the actual finite ladder and reservoir & \raggedright $\langle n\rangle=\bar n$; higher moment matching removes further slow modes \tabularnewline
\raggedright Spin-coherent preparation & \raggedright Binomial Dicke populations; a unique $q_\star$ cancels the first population mode & \raggedright Poisson populations of a coherent state with $|\alpha_{\rm coh}|^2=\bar n$ for first-mode cancellation \tabularnewline
\raggedright Exact $T=0$ support avoidance & \raggedright A nontrivial support face can occur when the lowest edge attaining the minimum downward rate satisfies $b_{\min}>1$ & \raggedright The lowest edge is slowest; the exact support face reduces to the vacuum \tabularnewline
\raggedright Mean-energy crossings & \raggedright Possible because several population modes contribute with preparation-dependent amplitudes & \raggedright Absent for the standard thermal oscillator mean energy, which relaxes with a single exponential \tabularnewline
\raggedright Diagonal phase control & \raggedright Exact OAT invariance for independently resolved edge dissipators & \raggedright Nonlinear number-dependent phases are generally visible to the grouped jump $a$ \tabularnewline
\bottomrule
\end{tabular}
\end{table*}
\section{Local bosonic correspondence and global relaxation}
\label{sec:bosonic-limit}

The large-$N$ discussion becomes especially transparent near the bottom of the Dicke ladder, where only a small number of collective excitations is occupied. In that regime the Holstein--Primakoff representation~\cite{HolsteinPrimakoff1940} expresses the collective spin operators in terms of bosonic operators $a$, with $[a,a^\dagger]=1$, and number operator $n=a^\dagger a$, so that
\begin{equation*}
  J_z=-\frac{N}{2}+n,
  \qquad
  J_-\simeq \sqrt{N}\,a,
\end{equation*}
for $n\ll N$.  Applied to the Hamiltonian used throughout this work, this gives, apart from a constant,
\begin{equation*}
  H=(\omega-\chi)n+\frac{\chi}{N}n^2.
\end{equation*}
Thus fixed $\chi$ and $n=O(1)$ lead to a harmonic oscillator of frequency $\omega_{\rm eff}=\omega-\chi$, with an anharmonic correction that vanishes as $1/N$.  The neighboring gaps,
$\Omega_n=\omega_{\rm eff}+\chi(2n-1)/N$, simultaneously collapse onto the same oscillator frequency.  The collapse of these frequencies establishes the local harmonic Hamiltonian; obtaining the grouped bosonic dissipator additionally requires the frequency-resolution hierarchy discussed in Sec.~\ref{sec:large-n}.

This description refers to a low-excitation limit with $\omega_{\rm eff}>0$ and a common reservoir coupling, in which the residual frequency differences can be neglected on the relaxation timescale. It does not follow from crowding alone: taking the fully resolving Davies limit at each finite $N$ before taking $N\to\infty$ retains independent edge jumps. We compare the finite ladder to the grouped effective oscillator, rather than identify these two orders of limits.

With the endpoint normalization $G_N(\Omega)=N^{-1}G_0(\Omega)$, the asymptotic collective factor $n(N-n+1)\sim Nn$ at fixed $n>0$ yields finite oscillator rates. Defining the net oscillator damping rate $\kappa$ and the thermal mean occupation $\bar n=[\exp(\beta\omega_{\rm eff})-1]^{-1}$ through
$G_0(+\omega_{\rm eff})=\kappa(\bar n+1)$ and $G_0(-\omega_{\rm eff})=\kappa\bar n$, the grouped large-$N$ generator becomes
\begin{equation*}
  \dot\rho=-i[\omega_{\rm eff}a^\dagger a,\rho]
  +\kappa(\bar n+1)\Diss[a]\rho
  +\kappa\bar n\Diss[a^\dagger]\rho .
\end{equation*}
Its population rates are $d_n=\kappa(\bar n+1)n$ and $u_n=\kappa\bar n(n+1)$.  This is the standard thermal-damping master equation for a harmonic oscillator~\cite{BreuerPetruccione}, studied directly in recent work on bosonic Mpemba relaxation~\cite{LonghiBosonic2024,LonghiQHO2025,Kheirandish2025}.

The oscillator's first backward population eigenfunction is proportional to $n-\bar n$ and has decay rate $\kappa$. For oscillator preparations with suitable finite moments, eliminating this contribution is therefore equivalent to
\begin{equation}
  \langle n\rangle_0=\bar n .
  \label{eq:dicke-to-qho-cancellation}
\end{equation}
Matching higher occupation moments can suppress further population modes~\cite{LonghiQHO2025}. The finite ladder, in contrast, requires $p\cdot\phi_1=0$ with its own backward eigenfunction. The local oscillator dynamics alone do not establish that the globally slowest population mode of the finite chain converges to the oscillator mode.

A bound on the global rate follows from the variational characterization of the reversible population gap. With $f(k)=\mathbf{1}_{k=N}$, the Dirichlet form is $\pi_N d_N$ and the Gibbs variance is $\pi_N(1-\pi_N)$, yielding
\begin{equation}
  \lambda_1(N)\le \frac{d_N}{1-\pi_N}.
  \label{eq:global-gap-bound}
\end{equation}
For example, take $\chi/\omega=-0.6$, $\beta\omega=0.6$, and $G_N(+\Omega)=\gamma e^{2(\Omega/\omega-1)}/N$. At fixed positive temperature $\pi_N\le e^{-\beta N\omega}$, while $d_N\to\gamma e^{-1.2}$. Consequently $\limsup_{N\to\infty}\lambda_1(N)\le0.301\gamma$, whereas the effective oscillator has $\kappa=\gamma e^{1.2}(1-e^{-0.96})\simeq2.05\gamma$. This example concerns the population generators and does not assume independent frequency resolution at arbitrarily large $N$. The upper boundary can thus carry a slow population process absent from the oscillator even though the rates near the lower boundary converge to their bosonic values. No general convergence of the global finite-ladder cancellation root follows from the Holstein--Primakoff mapping.

The spin-coherent preparation has a direct oscillator interpretation. Let $\alpha_{\rm coh}$ denote the complex amplitude of the limiting oscillator coherent state. Close to the south pole, take $q=|\alpha_{\rm coh}|^2/N$ while $N\to\infty$. The binomial Dicke distribution then approaches the Poisson distribution of a coherent oscillator state with mean occupation $|\alpha_{\rm coh}|^2$. For the effective oscillator itself, the mean occupation of the canceling coherent-state occupation is $|\alpha_{\rm coh}|^2=\bar n$. The state mapping does not imply $Nq_\star\to\bar n$ for the globally slow finite-ladder mode. The oscillator also distinguishes population from full-state relaxation. The oscillator obeys $\langle n(t)\rangle-\bar n=[\langle n(0)\rangle-\bar n]e^{-\kappa t}$, whereas its coherent displacement decays as $\langle a(t)\rangle=\langle a(0)\rangle e^{-(\kappa/2+i\omega_{\rm eff})t}$. A preparation can therefore remove the first population mode while retaining a slower coherent tail, consistent with the population--coherence separation established in Secs.~\ref{sec:full-state} and~\ref{sec:oat}. The population and coherence sectors of the damped oscillator have likewise been analyzed separately in Ref.~\cite{LonghiQHO2025}.
Table~\ref{tab:dicke-qho-comparison} compares the finite spin with the grouped low-excitation oscillator, distinguishing local kinetic correspondence from global relaxation.

The effective oscillator has its own preparation geometry. For a number distribution with $\langle n\rangle=\bar n<1$, the inequality $\sum_{n\ge1}p_n\le\sum_n np_n$ bounds the excited weight by $\bar n$. Thus its maximal excited weight is $\bar n\simeq e^{-\beta\omega_{\rm eff}}$, independently of the finite-ladder radius. The optimizing two-level distribution has weights $(1-\bar n,\bar n)$ on the vacuum and one-quantum states and therefore satisfies the same first-moment condition $\langle n\rangle=\bar n$. At exact zero temperature the oscillator has $d_n=\kappa n$, so the lowest transition $1\to0$ is always the slowest downward edge and the support face collapses to the vacuum alone. The larger zero-temperature support faces found in the interacting finite ladder therefore arise from its finite, interaction-shaped rate structure.

A second difference concerns energy crossings. For the thermal oscillator the mean energy is proportional to $\langle n\rangle$, and its deviation from equilibrium carries the single factor $e^{-\kappa t}$. Both mean-energy deviations carry the same exponential factor, so their ordering is preserved under this dynamics. Their full population distributions can nevertheless display Mpemba relaxation through mode cancellation or different photon statistics~\cite{LonghiBosonic2024,LonghiQHO2025,Kheirandish2025,deAraujo2026}. The oscillator consequently provides an exact example in which population-mode cancellation and energy-order inversion are inequivalent.

The phase-control result of Sec.~\ref{sec:oat} has a different counterpart in the grouped low-excitation oscillator. For independently resolved finite-spin edges, a diagonal unitary adds only an independent phase to each jump. In the grouped oscillator the edges enter the common jump $a$, and a nonlinear number-dependent phase is a symmetry of $\Diss[a]$ only if all adjacent phase factors agree modulo $2\pi$. Linear phases satisfy this condition, as do special discrete nonlinear phases. The $n^2$ phase generated by one-axis twisting in the Holstein--Primakoff representation can therefore affect the oscillator relaxation even though it leaves the independently resolved finite-spin trace distance invariant.

The local oscillator correspondence preserves the separation of population and coherence relaxation. The global gap bound, however, establishes that a slow process supported near the upper boundary can remain outside the low-excitation description; the collective cancellation criterion must then be obtained from the finite ladder itself.

\section{Preparation hierarchy and experimental signatures}
\label{sec:implications}

The spectral conditions acquire operational meaning through state families with distinct preparation controls. Dicke-state selection fixes the accessible downward paths, statistical mixtures vary the modal amplitude through level populations, and a collective rotation continuously redistributes those populations. Dephasing and one-axis twisting then separate coherence content from relative phase structure without changing the populations or mean energy. These operations leave the relaxation generator fixed after preparation. The corresponding measurement criteria are summarized in Table~\ref{tab:prep-readout-guide}.

\begin{table*}[t]
\caption{Preparation and readout guide for the state families used in this work.  Each row identifies what the preparation changes, a useful measurement, and the relaxation question addressed by that comparison.}
\label{tab:prep-readout-guide}
\setlength{\tabcolsep}{5pt}
\begin{tabular}{@{}p{0.14\textwidth}p{0.30\textwidth}p{0.19\textwidth}p{0.29\textwidth}@{}}
\toprule
\raggedright Preparation & \raggedright What is changed & \raggedright Useful readout & \raggedright Main question \tabularnewline
\midrule
\raggedright Dicke state & \raggedright One ladder level is occupied; there is no Dicke-basis coherence. & \raggedright Dicke populations $p_k(t)$ & \raggedright Which downward transitions are actually used during relaxation? \tabularnewline
\raggedright Two-Dicke mixture & \raggedright Population is shared between two selected levels; the state remains diagonal. & \raggedright Dicke populations; energy when needed & \raggedright How do the initially occupied levels and mean energy affect the relaxation? \tabularnewline
\raggedright CSS & \raggedright The parameter $q$ sets binomial populations, together with coherence between Dicke levels. & \raggedright Dicke populations; phase-sensitive readout for the full state & \raggedright Which $q=q_\star$ removes the slowest population contribution, and does coherence still set the late-time decay? \tabularnewline
\raggedright Dephased CSS & \raggedright The populations and mean energy match the parent CSS, while Dicke-basis coherences are removed. & \raggedright Coherence-sensitive readout or tomography, with matched population curves & \raggedright Is a remaining late-time tail carried by coherence rather than by populations? \tabularnewline
\raggedright OAT-twisted CSS & \raggedright The populations and mean energy match the parent CSS, while relative phases and transverse correlations can change. & \raggedright Phase-sensitive observables or tomography, with population checks & \raggedright Are these phase changes dynamically invisible for resolved transitions or visible when transitions are grouped? \tabularnewline
\bottomrule
\end{tabular}
\end{table*}

In a release protocol, the state is prepared in the symmetric sector and then allowed to relax under the chosen thermal generator~\cite{Davies1974,Davies1976,BreuerPetruccione}. State-resolved quantum Mpemba experiments provide precedents for combining controlled preparation with population and coherence reconstruction~\cite{Shapira2024,Joshi2024,ZhangStrong2025}. Repeated measurements at different release times give the populations, energy or coherence-sensitive observables appropriate to each comparison. In the effective oscillator, these include $P_n(t)$, $\langle n\rangle(t)$ and field quadratures. The settling times studied here begin at release and do not include the time or resources required to prepare the initial state.

At zero temperature, a Dicke state or a two-level mixture supported below the lowest slow edge never places population above it during directed relaxation. Population-resolved measurements therefore test support avoidance directly. At sufficiently low positive temperature, the extremal canceling distribution in Eq.~\eqref{eq:low-temperature-optimizer} can be prepared by classical randomization between the ground and first excited Dicke states, with first-excited-state probability $u_0/\lambda_1$. It realizes the exact maximal excited-state population allowed by cancellation without requiring coherence or a multilevel state optimization.

At positive temperature, the unique CSS cancellation probability specifies the collective rotation angle $\theta_\star=2\arcsin\sqrt{q_\star}$ measured from the ground-state pole. Scanning this angle and fitting the late-time population deviations yields a first-mode amplitude that changes sign at cancellation. For a small angular error, $\delta q=\tfrac12\sin\theta_\star\,\delta\theta+O(\delta\theta^2)$, so Eq.~\eqref{eq:robustness-time-dependent} translates the leading-envelope tolerance into an estimate of the required angular precision. The full-state settling-time comparison at a prescribed trace distance determines whether suppressing the population mode is operationally advantageous. In the effective thermal oscillator the corresponding population target is $|\alpha_{\rm coh}|^2=\bar n$, rather than a presumed scaling of the finite-spin root.

The mean energy also offers a population diagnostic. A crossing is visible in $\langle H\rangle(t)$ without reconstructing the state, but does not by itself establish cancellation. Since $\epsilon_1>0$ for the ordered ladder, a calibrated late-time energy fit can estimate $a_1$ when the first mode is resolved from the faster contributions. Population-resolved measurements give an independent check.

Coherence-sensitive measurements distinguish the parent CSS from its dephased counterpart even when their population and energy curves coincide. The measured observable must overlap with the coherence responsible for the slow contribution. A single phase-sensitive signal need not determine the full-state trace distance; reconstructing that distance generally requires sufficient state tomography.

A dephased CSS can be prepared in several ways. One implementation randomizes the azimuthal phase uniformly between experimental repetitions and averages the resulting data, removing Dicke-basis coherences while preserving the Dicke populations. Any alternative procedure that produces the same density matrix provides the same comparison.

A controlled CSS--OAT comparison tests phase sensitivity without changing the initial populations. The exact resolved-channel invariance predicts identical trace-distance curves, whereas grouped cross terms can make the phase transformation observable~\cite{KitagawaUeda1993,Leroux2010,Ma2011,Bohnet2016,Song2019}. Interpreting a measured difference as a consequence of frequency grouping requires independent characterization of preparation errors and Hamiltonian imperfections.

A separate experimental requirement is preservation of the symmetric spin sector. Independent local emission can change the total spin, even for an initially symmetric Dicke state. For a single local emission event at excitation $k>0$, the conditional probability to remain in the symmetric sector is $(N-k+1)/N$: the projection of $\sigma^-_i\ket{k}$ onto the symmetric sector is $J_-\ket{k}/N$, with squared norm $k(N-k+1)/N^2$, whereas the total squared norm is $k/N$. Local thermal channels that connect all spin sectors and satisfy detailed balance can instead equilibrate to the full Gibbs state, whose excitation weights include the multiplicity $\binom Nk$. Such sector transfer gives a distinct mechanism for collective anomalous relaxation~\cite{Saliba2026}. It cannot in general be represented by adding a local loss rate to the symmetric birth--death chain. The present predictions concern dynamics confined to the symmetric sector; a quantitative leakage model would require resolving the additional sectors.

\section{Conclusion}
\label{sec:conclusion}

The relaxation of a system towards equilibrium can be controlled through its initial preparation without modifying the underlying dynamics or the stationary state. The interacting collective spin provides a physical setting in which the interplay between collective transition strengths, interaction-dependent energy spacings and reservoir spectral response determines which relaxation processes can be selectively suppressed. At zero temperature, preparations supported below the lowest of the slowest downward transitions avoid those transitions altogether. Thermal absorption changes this mechanism: even arbitrarily weak excitation makes the entire ladder accessible, and eliminating the slowest population contribution requires balancing the signed contributions of the initially occupied levels. For a finite reversible ladder with positive adjacent energy gaps and finite positive limiting downward rates, the maximum excited-state population compatible with this cancellation is given exactly, at sufficiently low temperature, by the ratio of the first thermal absorption rate to the global population relaxation gap. A mixture of the ground and first excited levels uniquely attains this maximum. Although the cancellation set contracts exponentially towards the ground state upon cooling, a continuous family of excited preparations can avoid the slowest decay at exactly zero temperature when the kinetic bottleneck lies above the lowest transition. Thermal excitation therefore changes the geometry of the preparations capable of suppressing slow relaxation without introducing a discontinuity in finite-time population dynamics.

This preparation geometry acquires operational meaning through familiar quantum states and accessible control operations. Whereas changing the initial Gibbs temperature cannot eliminate the slowest population mode in a nonstationary preparation, a single collective spin rotation selects a unique spin-coherent excitation probability that satisfies the cancellation condition. Dicke states and their statistical mixtures provide direct control over the occupied levels and population-mode amplitudes. Dephasing a spin-coherent state isolates the contribution of quantum coherence without changing its populations or mean energy, revealing when long-lived coherences limit or prevent acceleration of the complete quantum state. One-axis twisting provides a complementary control by modifying relative phases while preserving the populations, energy, purity and magnitudes of the initial Dicke-basis coherences. For independently resolved transitions, an exact dissipative symmetry makes the entire trace-distance relaxation curve invariant under arbitrary diagonal phase transformations. Collective dissipative channels can break this symmetry, making relative phases an additional physical resource for controlling relaxation. Reservoir resolution can therefore determine which properties of a quantum-state preparation influence its subsequent evolution.

The energetic, spectral and operational manifestations of relaxation reflect different properties of the initial state. The convex geometry of the admissible preparations establishes how states with identical mean energies can carry different amplitudes of the slow population mode. Energy crossings can therefore occur without exact mode cancellation, while the stochastic ordering of spin-coherent populations preserves their energy ordering even when their trace distances from equilibrium exhibit inversions. The operational advantage of a cancellation preparation is determined jointly by the lifetimes and amplitudes of the relaxation modes. The finite-size analysis demonstrates substantial reductions in equilibration time through collective preparation control and identifies the mechanism governing their dependence on system size and target accuracy. The preparation-tolerance analysis further connects the precision required to suppress a slow contribution to the spectral acceleration and the duration of its observation. These results translate spectral cancellation into concrete prescriptions for state preparation and measurement, allowing relaxation protocols to be assessed through physically measurable quantities rather than asymptotic decay rates alone.

The distinction between local kinetics and global relaxation is equally important when constructing effective descriptions of collective systems. Although the low-excitation harmonic-oscillator correspondence reproduces the transition rates near the lower boundary of the collective ladder, a slow process near its upper boundary can determine the global population gap. The analytical spectral bound establishes that convergence of local transition rates does not guarantee convergence of the global relaxation spectrum. Consequently, matching the initial mean occupation to its thermal value, which eliminates the first population contribution of the effective oscillator, need not identify the cancellation preparation of the finite collective system. Effective descriptions intended for relaxation control must therefore account for the kinetic processes that determine the relevant global decay modes, in addition to reproducing the dynamics within the occupied energy window.

The population constraints extend beyond collective spin relaxation. The monotonicity of the first population eigenfunction follows from the structure of finite irreducible birth--death processes~\cite{KarlinMcGregor1959,KeilsonKester1977,Chen1996}, while the exact low-temperature cancellation radius, its unique optimizer and the restriction on Gibbs preparations follow under the corresponding rate and energy assumptions. These results apply to suitable classical stochastic systems, including reversible chemical reaction ladders~\cite{AndrieuxGaspard2008}, whenever their dynamics satisfy those conditions. The emergence of a singular preparation geometry is governed by the location of the slowest transitions in the absorbing limit rather than by the microscopic origin of the transition rates. The collective spin adds quantum preparation freedoms to this general stochastic structure. Through the Schwinger representation~\cite{Schwinger1952}, the interacting ladder also describes particle transfer between two interacting bosonic modes with conserved total occupation, provided the Hamiltonian and dissipative channels are matched. Two-mode condensates and dissipative bosonic transport provide physical contexts for these ingredients~\cite{Milburn1997,Garbe2024}, while a single anisotropic large spin offers another equivalent representation. More generally, the diagonal-phase covariance extends to multilevel quantum systems with independently resolved transitions, establishing why identical population kinetics can coexist with distinct full-state relaxation.

Further physical mechanisms emerge when the closed-ladder description is extended. Local dissipation can redistribute population among different total-spin sectors and alter the stationary state~\cite{Shammah2018,Saliba2026}, while transverse coherent driving can couple populations and coherences directly. The crossover between independently resolved and collective transitions requires a microscopic description of the dissipative correlations that survive when neighboring transition frequencies become comparable to their linewidths~\cite{FarinaGiovannetti2019,Trushechkin2021,Potts2021,VaarantaCattaneo2026}. The simultaneous low-temperature and large-system limits also raise questions beyond the fixed-size preparation geometry established here. Experimental implementations can complement the present release-time analysis by accounting for preparation resources and the temperature dependence of microscopic reservoirs. These directions introduce additional physical mechanisms through which relaxation can be controlled. The present results establish a common foundation for their investigation by connecting the geometry of initial preparations, the kinetic structure of stochastic relaxation and the symmetries of quantum dissipation to the operational control of equilibration.

\begin{acknowledgments}
	This study was financed in part by the Coordena\c{c}\~ao de Aperfei\c{c}oamento de Pessoal de N\'ivel Superior -- Brasil (CAPES) -- Finance Code 001, and by Petrobrás/CENPES, grant No. 2025/00505-2.
\end{acknowledgments}

\section*{Data and code availability}
The data and numerical code supporting the findings of this study are available from the corresponding author upon reasonable request.

\section*{Declaration of generative AI and AI-assisted technologies in the writing process}
During the preparation of this work, the authors used OpenAI ChatGPT to assist with literature organization, manuscript development, scientific discussion and code-assisted analytical and numerical cross-checks. The authors reviewed and edited the resulting material and take full responsibility for the content of the publication.

\appendix

\section{Exact small-ladder spectra and Jordan structure}
\label{app:small-ladder-generators}

For the three-level ($N=2$) ladder, the explicit matrix
representation of the population generator $L$ introduced
in Sec.~\ref{sec:general-formalism} is denoted by $Q_{N=2}$,
\begin{equation*}
  Q_{N=2}=
  \begin{pmatrix}
    -u_0 & d_1 & 0\\
    u_0 & -(d_1+u_1) & d_2\\
    0 & u_1 & -d_2
  \end{pmatrix}.
\end{equation*}
Factoring the stationary root from $\det(Q_{N=2}+\lambda I)$ leaves a quadratic whose two positive roots are the population decay rates,
\begin{equation}
\begin{aligned}
  \lambda_{\pm}&=\frac{S\pm\sqrt{S^2-4P}}{2},\\
  S&=u_0+d_1+u_1+d_2,\\
  P&=u_0u_1+u_0d_2+d_1d_2.
\end{aligned}
  \label{eq:app-n2-population-eigenvalues}
\end{equation}
The population gap is $\lambda_1=\lambda_-$ and the second rate is $\lambda_2=\lambda_+$. Half the sum of the escape rates of the two participating levels gives each independent resolved coherence rate,
\begin{equation}
\begin{aligned}
  \Gamma_{01}&=\frac{u_0+d_1+u_1}{2},\\
  \Gamma_{02}&=\frac{u_0+d_2}{2},\\
  \Gamma_{12}&=\frac{d_1+u_1+d_2}{2}.
\end{aligned}
  \label{eq:app-n2-coherence-rates}
\end{equation}
Equations~\eqref{eq:app-n2-population-eigenvalues} and \eqref{eq:app-n2-coherence-rates} give the exact rates compared in Fig.~\ref{fig:fullstate-strong-map}.

For $N=4$ at zero temperature, $\chi=0$, and a flat positive-frequency reservoir, the population generator is
\begin{equation*}
  \frac{Q_4}{\gamma}=
  \begin{pmatrix}
    0&4&0&0&0\\
    0&-4&6&0&0\\
    0&0&-6&6&0\\
    0&0&0&-6&4\\
    0&0&0&0&-4
  \end{pmatrix}.
\end{equation*}
The flat-cascade Jordan structure~\cite{HolzingerDicke2026} follows from the rank of the shifted generators. The eigenvalues $-4\gamma$ and $-6\gamma$ each have algebraic multiplicity two.  With $I$ the $5\times5$ identity matrix,
\begin{equation*}
\begin{aligned}
  \dim\ker(Q_4+4\gamma I)&=1,
  &\dim\ker(Q_4+4\gamma I)^2&=2,\\
  \dim\ker(Q_4+6\gamma I)&=1,
  &\dim\ker(Q_4+6\gamma I)^2&=2.
\end{aligned}
\end{equation*}
Each repeated decay rate therefore belongs to a size-two Jordan block. The population of level one, obtained by integrating the successive downward equations for an initial $\delta_j$, isolates the preparation-dependent generalized contributions:
\begin{align*}
  [e^{Q_4t}\delta_3]_1
  &=9\left(e^{-4\gamma t}-e^{-6\gamma t}-2\gamma t e^{-6\gamma t}\right),\\
  [e^{Q_4t}\delta_4]_1
  &=36\left[(\gamma t-1)e^{-4\gamma t}+(\gamma t+1)e^{-6\gamma t}\right].
\end{align*}
The $k=3$ preparation therefore excites the generalized $6\gamma$ sector but contains no $t e^{-4\gamma t}$ contribution, whereas the top state excites generalized components in both repeated-rate sectors.

The same rate degeneracies have a coherence counterpart when the downward jump is $J_-$. For the bare Hamiltonian at $\chi=0$ and $T=0$, the sector $(\rho_{20},\rho_{31},\rho_{42})^{\mathsf T}$ of Dicke order two evolves with the matrix
\begin{equation*}
  -2i\omega I_3+\gamma
  \begin{pmatrix}
    -3 & \sqrt{24} & 0\\
    0 & -5 & \sqrt{24}\\
    0 & 0 & -5
  \end{pmatrix}.
\end{equation*}
The common imaginary part is fixed by the equal level spacings. The repeated eigenvalue $-5\gamma-2i\omega$ has a single eigenvector, so a supported generalized coherence produces a polynomial prefactor $t$ multiplying its exponential decay. A Lamb shift that splits the order-two oscillation frequencies can lift this degeneracy.

The interaction separates each reflected pair of transition frequencies symmetrically about $\omega$.  Writing $\Omega_k=\omega-\Delta_k$ and $\Omega_{5-k}=\omega+\Delta_k$, with $\Delta_k=(5-2k)\chi/4$, and using $C_k=C_{5-k}$ gives
\begin{equation*}
\begin{aligned}
  d_k-d_{5-k}
  &=C_k\!\left[G(\omega-\Delta_k)-G(\omega+\Delta_k)\right]\\
  &=-2C_k\Delta_k G'(\omega)+O(\Delta_k^3).
\end{aligned}
\end{equation*}
For $k=1$ and $k=2$, this reproduces Eqs.~\eqref{eq:n4-split-outer} and \eqref{eq:n4-split-inner}.  A strictly flat reservoir preserves both reflected rate equalities exactly.  If $G'(\omega)=0$, the leading Taylor splitting is set by the first nonzero higher odd derivative, if one exists. An even response about $\omega$ preserves the reflected rate equalities.

\section{Low-temperature cancellation geometry}
\label{app:finite-temperature-geometry}

The radius theorem uses the first backward eigenfunction of a finite reversible nearest-neighbor ladder. At positive temperature, the conductances $c_k=\pi_k u_k=\pi_{k+1}d_{k+1}$ are strictly positive for $k=0,\ldots,N-1$. Multiplication of the backward eigenvalue equation by the stationary weights and summation from $0$ to $k$ telescopes the adjacent fluxes, yielding
\begin{equation}
  c_k\,[\phi_1(k+1)-\phi_1(k)]
  =-\lambda_1\sum_{j=0}^{k}\pi_j\phi_1(j).
  \label{eq:app-flux-identity}
\end{equation}
The first nonconstant eigenfunction has one sign change by the oscillation theorem for irreducible reversible birth--death chains \cite{KarlinMcGregor1959,KeilsonKester1977,Chen1996}. Choose the orientation $\phi_1(0)<0<\phi_1(N)$. Its zero Gibbs mean implies that each partial sum on the right of Eq.~\eqref{eq:app-flux-identity} is strictly negative for $k<N$: before the sign change the included terms are nonpositive, and after it the remaining terms are nonnegative with a strictly positive endpoint. Since $c_k>0$, Eq.~\eqref{eq:app-flux-identity} implies $\phi_1(k+1)>\phi_1(k)$ at every edge.

For fixed finite $N$ and positive gaps, as $\beta\to\infty$ every upward rate vanishes and the downward rates tend to finite positive limits. The population generator tends to a triangular pure-death generator with eigenvalues $0,-d_1(T=0),\ldots,-d_N(T=0)$. Continuity of the finite-dimensional spectrum gives $\lambda_1\to d_*>0$, irrespective of multiplicity of the limiting minimum. In particular $u_0<\lambda_1$ at sufficiently low positive temperature. At the lower boundary,
\begin{equation}
  u_0[\phi_1(1)-\phi_1(0)]
  =-\lambda_1\phi_1(0).
  \label{eq:app-boundary-eigenvalue}
\end{equation}
It follows that $\phi_1(1)=\phi_1(0)(1-\lambda_1/u_0)>0$. All excited levels therefore have positive modal values in this regime.

For any $p\in\mathcal M_\beta$, write $r=1-p_0$. Monotonicity gives
\begin{equation*}
  0=\sum_k p_k\phi_1(k)
  \ge (1-r)\phi_1(0)+r\phi_1(1).
\end{equation*}
Rearranging gives $r\le -\phi_1(0)/[\phi_1(1)-\phi_1(0)]$. Equality requires that all excited weight be at level one because the eigenfunction is strictly increasing. Since $\phi_1(0)<0<\phi_1(1)$, the two-level distribution solving
\begin{equation}
  (1-r)\phi_1(0)+r\phi_1(1)=0
  \label{eq:app-low-temperature-cancellation}
\end{equation}
is physical and attains the bound. Using Eq.~\eqref{eq:app-boundary-eigenvalue}, the unique optimum is
\begin{equation}
  r=\frac{-\phi_1(0)}{\phi_1(1)-\phi_1(0)}
  =\frac{u_0}{\lambda_1}.
  \label{eq:app-radius-proof}
\end{equation}
Equations~\eqref{eq:low-temperature-radius} and \eqref{eq:low-temperature-optimizer} follow, with the exponential scale in Eq.~\eqref{eq:low-temperature-radius-scaling} obtained by detailed balance and the limiting gap. Since the Hausdorff distance in total variation from $\mathcal M_\beta$ to the singleton $\{\delta_0\}$ is precisely $R_\beta$, the convergence of the preparation sets follows directly. Independently, the directed paths of Sec.~\ref{subsec:support-rule} give the zero-temperature support face of dimension $b_{\min}-1$. Their comparison establishes the singularity whenever $b_{\min}>1$.

\section{Covariance criterion for resolved and grouped dissipation}
\label{app:phase-control}

The resolved and grouped covariance properties follow from a single criterion for a dissipative block built from distinct lowering edges $A_k=\sqrt{C_k}\ket{k-1}\bra{k}$,
\begin{equation}
  \mathcal L_C\rho
  =\sum_{k,l}C_{kl}
  \left(
    A_k\rho A_l^\dagger
    -\frac12\{A_l^\dagger A_k,\rho\}
  \right),
  \label{eq:app-kossakowski-block}
\end{equation}
where the positive semidefinite Kossakowski matrix $C$ contains the bath correlations and frequency grouping (distinct from the scalar Dicke factors $C_k$) in the weak-coupling or coarse-grained description \cite{Davies1974,FarinaGiovannetti2019,Trushechkin2021,Potts2021,VaarantaCattaneo2026}.  Suppose a diagonal unitary acts on the edge operators as $U_fA_kU_f^\dagger=e^{i\theta_k}A_k$, and write $\Phi\equiv\operatorname{diag}(e^{i\theta_k})$.
The Hamiltonian part is separately covariant when it commutes with $U_f$.  Conjugating the superoperator by $\rho\mapsto U_f\rho U_f^\dagger$ replaces $C$ by $\Phi C\Phi^\dagger$. Covariance of the block is therefore equivalent to
\begin{equation}
  \Phi C \Phi^\dagger=C.
  \label{eq:app-covariance-criterion}
\end{equation}
Equivalently, every nonzero cross coefficient must satisfy
\begin{equation}
  C_{kl}\ne0
  \quad\Longrightarrow\quad
  e^{i(\theta_k-\theta_l)}=1.
  \label{eq:app-cross-phase-condition}
\end{equation}

For independently resolved transitions, $C$ is diagonal, so Eq.~\eqref{eq:app-covariance-criterion} is automatic for arbitrary edge phases.  This is the resolved covariance used in Eq.~\eqref{eq:oat-covariance}.  For an exactly degenerate frequency block, $A_-(\Omega)=\sum_{k:\,\Omega_k=\Omega}A_k^-$, and the corresponding dissipator contains off-diagonal cross terms between all edges in that block.  Covariance then requires the phases $\theta_k$ to agree modulo $2\pi$ on every connected set of edges with nonzero cross coefficients. A linear $f(J_z)$ is sufficient, but not necessary: a nonlinear phase can also give identical phase factors on the discrete ladder at special angles. Generic OAT angles give different neighboring phase increments and violate Eq.~\eqref{eq:app-cross-phase-condition}. Necessity follows because for distinct lowering edges $A_l^\dagger A_k=0$ when $k\ne l$. Acting on $\ket{k}\bra{l}$, the difference of the transformed and original blocks has a $\ket{k-1}\bra{l-1}$ coefficient equal to $\sqrt{C_k C_l}(e^{i(\theta_k-\theta_l)}-1)C_{kl}$. Each such coefficient must vanish. The raising block obeys the corresponding condition with the conjugate edge phases.

The same criterion applies to partially resolved or coarse-grained generators once their matrix $C_{kl}$ has been derived.  In that regime the off-diagonal coefficients depend on the bath correlation function and the chosen coarse-graining scale.  The independently resolved and exactly grouped limits used in the main text are therefore the two controlled endpoints of this more general crossover.

\bibliographystyle{apsrev4-2}
\bibliography{references}

\end{document}